\documentclass[journal]{IEEEtran}
\IEEEoverridecommandlockouts
\usepackage[cmex10]{amsmath}
\usepackage{amssymb,bm,amsthm,mathtools}
\usepackage{graphicx}
\usepackage[caption=false,font=footnotesize]{subfig}
\usepackage[dvipsnames]{xcolor}
\usepackage{microtype,booktabs,cite,url}
\usepackage{algorithm,algorithmic}
\usepackage{pgfplots}
\pgfplotsset{compat=1.18}
\usepgfplotslibrary{groupplots}
\usetikzlibrary{calc}
\definecolor{colRZF}  {RGB}{161, 33, 33} 
\definecolor{colWMMSE}{RGB}{ 80, 80, 80}
\definecolor{colGIM}  {RGB}{ 80,138,130} 
\definecolor{colSOCP} {RGB}{ 33, 68,161}
\definecolor{colFLAT} {RGB}{180,165,  130}
\definecolor{colZF}   {RGB}{118, 74,163}
\def\lw{0.9pt}

\usepackage[caption=false]{subfig}
\usepackage{titlesec}
\titlespacing*{\section}
  {0pt}{1.0ex plus 0.2ex minus 0.2ex}{0.5ex}
\titlespacing*{\subsection}
  {0pt}{0.8ex plus 0.2ex minus 0.2ex}{0.4ex}
\usepackage{needspace}
\pgfplotsset{every axis/.append style={grid=both,
  grid style={line width=0.3pt,color=gray!20},
  major grid style={line width=0.4pt,color=gray!35}}}

\DeclareMathOperator{\rank}{rank}
\DeclareMathOperator{\diag}{diag}
\DeclareMathOperator*{\argmax}{arg\,max}

\renewcommand{\Re}{\operatorname{Re}}
\newcommand{\Hmat}{\bm{H}}
\newcommand{\Wmat}{\bm{W}}
\newcommand{\hk}{\bm{h}_k}
\newcommand{\wk}{\bm{w}_k}
\newcommand{\CN}{\mathcal{CN}}
\newcommand{\CC}{\mathbb{C}}
\newcommand{\bPhi}{\bm{\Phi}}
\newcommand{\bOmega}{\bm{\Omega}_\perp}
\newcommand{\zmat}{\bm{Z}}
\newcommand{\bLambda}{\bm{\Lambda}}
\newcommand{\bP}{\bm{P}}
\newcommand{\Mcal}{\mathcal{M}}
\newcommand{\Jfun}{\mathcal{J}}
\newtheorem{theorem}{Theorem}

\newtheoremstyle{propositionstyle}{3pt}{3pt}{\normalfont}{0pt}{\itshape}{.}{.5em}{}
\theoremstyle{propositionstyle}
\newtheorem{proposition}{Proposition}
\newtheoremstyle{remarkstyle}{3pt}{3pt}{\normalfont}{0pt}{\itshape}{.}{.5em}{}
\theoremstyle{remarkstyle}
\newtheorem{remark}{Remark}
\newtheoremstyle{corollarystyle}{3pt}{3pt}{\normalfont}{0pt}{\itshape}{.}{.5em}{}
\theoremstyle{corollarystyle}

\newtheoremstyle{lemmastyle}{3pt}{3pt}{\normalfont}{0pt}{\itshape}{.}{.5em}{}
\theoremstyle{lemmastyle}
\newtheorem{lemma}{Lemma}
\theoremstyle{plain}
\newcommand{\NlogA}{1.42}     
\newcommand{\NlogB}{0.38}     
\newcommand{\NlogR}{0.98}

\newcommand{\NpsatBig}{5.4}   
\newcommand{\Nrel}{3\times10^{-11}} 
\newcommand{\NcsiPen}{0.65}   
   
\newcommand{\NfeasZero}{22}   
\begin{document}
\title{Rate-Invariant Precoding: Chebyshev-Flat Per-Antenna Power\\
       for Energy-Efficient Massive MIMO at Zero Rate Cost}
\author{Hernan X.~Cordova,~\IEEEmembership{Senior~Member,~IEEE}
\thanks{The author is a Visiting Researcher with the Signal Processing Systems Group, Department of Electrical Engineering, Eindhoven University of Technology, Eindhoven, The Netherlands (e-mail: h.x.cordova@tue.nl), and is with the Quantum Photonics and Signal Processing Research Department, QuMind Research, The Netherlands.}\thanks{This work will be submitted to the IEEE for possible publication. Copyright may be transferred without notice, after which this version may no longer be accessible.}}
\markboth{Preprint}{Cordova: Rate-Invariant Precoding}
\maketitle
\begin{abstract}
Per-antenna power constraints (PAPC) arise wherever each RF chain drives its own
power amplifier---in digital, hybrid, and cell-free arrays alike. Recent work shows that
flat per-antenna power profiles raise amplifier efficiency, but existing
flat-precoding designs reach flatness by re-solving a constrained beamformer,
trading a small but nonzero rate. We show the trade-off is avoidable exactly. For the
minimum mean-square-error (MMSE), equivalently regularised zero-forcing (RZF),
baseline, the set of precoders sharing its effective channel forms a
rate-invariant manifold. Every per-user signal-to-interference-plus-noise ratio
(SINR) is fixed on this manifold, while its null-space coordinate reshapes the
per-antenna power profile. We prove that any convex and nondecreasing functional
of the power profile, such as the peak per-antenna power, is minimised over the manifold
at exactly zero rate cost, by a convex program with active-set optimality. The
resulting flat profile realises the minimax (Chebyshev, equiripple) optimum of the
per-antenna loads and, when the array equalises, their max--min-fair allocation
across the amplifiers. We call
the design the generalized-inverse-matrix (GIM) precoder. Minimising
the peak flattens the profile and shrinks the amplifier back-off, so GIM attains
the amplifier-efficiency benefit of flat precoding while preserving the full sum
rate, leaving every user rate exactly unchanged. We characterise the large-array scaling of the attainable gain, show that
the peak-to-average ratio grows only logarithmically in the array, and prove that
the zero-rate-cost property is an algebraic identity, hence exact under spatially
correlated and line-of-sight channels and degrading only to second order under
imperfect CSI. A single-loop subgradient solver realises the design at a
per-iteration cost that grows only linearly with the array size.
\end{abstract}
\section{Introduction}
\label{sec:intro}
\IEEEPARstart{L}{inear} precoding is the workhorse of the massive MIMO downlink,
and the regularised zero-forcing (RZF) precoder, equivalently the minimum
mean-square-error (MMSE) precoder, is its de facto baseline
\cite{bjornson2014optimal,bjornson2017massive,wagner2012large}. A fully digital
array gives every antenna port its own radio-frequency chain and power amplifier
(PA). The governing hardware limit is therefore per-antenna rather than total: the
power radiated by each port must respect a budget fixed by that port's amplifier
\cite{yu2007transmitter}. Per-antenna power constraints (PAPC) are central to
hybrid analog--digital arrays \cite{ahmed2018survey,elayach2014sparse}, to
cell-free deployments \cite{bjornson2020scalable,wang2025maxmin,yang2026deepunfolding},
and to the large-aperture arrays envisaged for 6G \cite{bjornson2019massive,tech6G2023}.

Two properties of PAPC frame this paper. First, under total power the
Moore--Penrose pseudo-inverse is the unique optimal generalised inverse for
zero-forcing, since any null-space addition raises the Frobenius norm without
changing the effective channel~\cite{wiesel2008}; that optimality does not survive
the move to PAPC, where only the per-antenna power \emph{profile} matters.
Second, the per-antenna profile is itself an energy lever: amplifier efficiency
collapses far below saturation, so a flat profile, close to its common mean, keeps
every PA near its efficient point and lets the array use smaller amplifiers
\cite{moghadam2018hybridpa}. This is the premise of recent flat
precoding \cite{sohrabi2025flat}, which appends per-antenna power bounds to a
weighted-sum-rate (WSR) objective; it raises amplifier efficiency at a small but nonzero
rate cost, since flatness constrains the rate-bearing beamformer and the design is
re-solved under that constraint~\cite{sohrabi2025flat}.

\textbf{The critical observation.} Prior work treats the per-antenna profile as a
quantity to be bounded, constrained, or traded against rate. We observe that it need
not be traded at all. For any baseline, the precoders sharing its effective channel
form an affine set on which every user signal-to-interference-plus-noise ratio (SINR)
is constant, since a null-space addition
leaves the effective channel unchanged; we call it the rate-invariant manifold. Rate
and the power-shaping profile decouple on it: this
profile is a free design dimension,
orthogonal to rate, and any convex nondecreasing functional of it is minimised without
changing one SINR (Theorem~\ref{thm:manifold}). Fixing the rate at the efficient,
interference-aware MMSE operating point and spending the entire freedom on the
profile, minimising the peak per-antenna power flattens it and shrinks the amplifier
back-off, so PAPC feasibility, flatness, and amplifier efficiency are served at zero
rate cost. The flat optimum is the Chebyshev (equioscillation) point of the
per-antenna loads---the power-domain analog of equiripple design---and at the same
time their max--min-fair (MMF) allocation across amplifiers. This is the point the
flat-precoding and null-space lines miss: the energy benefit they pursue by
constraining the rate-bearing beamformer is already free once the rate is fixed and
the profile is the sole objective.

\textbf{Why it was not seen before.} The null-space freedom of the generalised
inverse is classical, but it was spent on other objectives: the zero-forcing (ZF)
throughput line let the rate float and maximised it under the per-antenna constraint
(Table~\ref{tab:sota}); the peak-to-average power ratio (PAPR) and power-variance line
used it heuristically, without a per-antenna-peak certificate. In both the profile was
a byproduct. What exposes it is fixing the SINR targets at the efficient MMSE/RZF operating point and spending the entire freedom on the profile with a convex
certificate---a baseline that matters not because the invariance is unique to it but
because it is the Karush--Kuhn--Tucker (KKT)-optimal, most power-efficient start for
those targets.

\textbf{Related work.} \emph{Generalised-inverse and null-space precoding.}
Wiesel~\emph{et~al.}~\cite{wiesel2008} tied ZF precoding to generalised inverses and
proved pseudo-inverse optimality under total power; under PAPC they optimise the inverse
for fairness or throughput, but within the ZF class, with a \emph{rate-coupled} objective
(the inverse choice moves the sum rate) and no MMSE/RZF baseline. Kaviani~\emph{et~al.}~\cite{kaviani2011optimal}
maximise ZF throughput over the null space under PAPC, again trading rate for the
null-space choice; Suzuki~\emph{et~al.}~\cite{suzuki2018papr} shape it to curb
time-domain PAPR on ZF, a heuristic without a per-antenna-peak certificate.
\emph{Per-antenna and quality-of-service (QoS) formulations.} Yu and
Lan~\cite{yu2007transmitter} solved per-antenna-constrained beamforming by
uplink--downlink duality for average power; Chi~\emph{et~al.}~\cite{chi2023qos}
meet QoS under PAPC by
weighted MMSE (WMMSE), coupling the profile to rate;
Jedda~\emph{et~al.}~\cite{jedda2016instantaneous} enforce an instantaneous
per-antenna peak for constant-envelope fronts. \emph{Energy-efficient (EE) and flat
precoding.} Fractional-programming
designs~\cite{shen2018fractional,bjornson2014optimal} maximise a rate-over-power
ratio, coupling rate and power. Flat precoding~\cite{sohrabi2025flat}, the closest in
aim, reaches flatness under the same Doherty PA model by \emph{re-solving a
flatness-constrained beamformer}; its rate loss is empirically small but nonzero and
not guaranteed, whereas we leave the baseline rate \emph{exactly} unchanged for any
baseline, with no re-optimisation (reimplemented and benchmarked in
Sec.~\ref{sec:num}). \emph{Nonlinear-PA and hardware-aware precoding.}
Distortion-aware designs~\cite{aghdam2019mmwave,aghdam2021massive,moghadam2018hybridpa,sheemar2022hybrid}
pre-compensate PA nonlinearity; we instead reduce the back-off it needs. \emph{Algorithms and robustness.} A projected null-space
subgradient~\cite{boyd2003subgradient,razaviyayn2013unified} is benchmarked per trial
against an SOCP~\cite{boyd2004convex,cvx,gb08,garstka2021cosmo} (equivalently an
SDR~\cite{luo2008dynamic}); WMMSE~\cite{shi2011wmmse,christensen2008} and
majorization-minimization~\cite{sun2024manifold} furnish the rate baselines; robustness
draws on~\cite{kim2023decentralized,zou2025robust,wagner2012large}. \emph{In short,}
prior designs change a rate-coupled or constrained beamformer; we isolate the profile as
a \emph{rate-invariant} degree of freedom and characterise its optimum---a Chebyshev
equioscillation~\cite{cheney1966}, as in equiripple design~\cite{parksmcclellan1972}---and
its large-array scaling.
\def\fcS{0.85}%
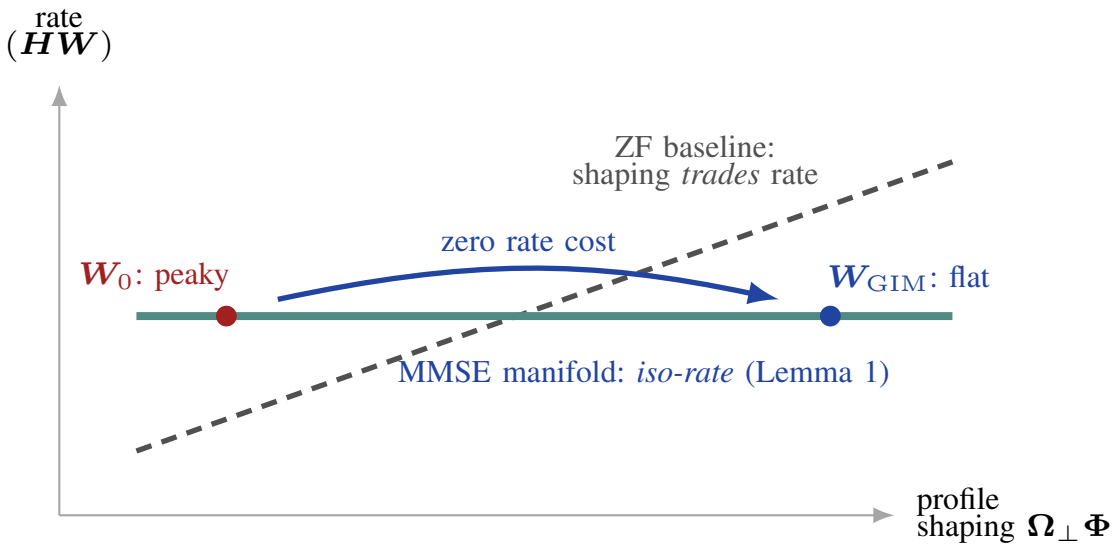
\begin{figure}[t]\centering
\begin{tikzpicture}[scale=\fcS,every node/.append style={scale=\fcS},font=\footnotesize,>=latex]
\draw[->,gray!70] (0,0)--(6.5,0);
\node[black,align=left,anchor=west] at (6.55,0){\scriptsize profile\\[-3pt]\scriptsize shaping $\bOmega\bPhi$};
\draw[->,gray!70] (0,0)--(0,3.35);
\node[black,align=center,anchor=south] at (0,3.4){\scriptsize rate\\[-3pt]\scriptsize $(\Hmat\Wmat)$};
\draw[colWMMSE,densely dashed,line width=1pt] (0.6,0.5)--(6.95,2.75);
\node[colWMMSE,align=center] at (4.95,2.74){\scriptsize ZF baseline:\\[-3pt]\scriptsize shaping \emph{trades} rate};
\draw[colGIM,line width=1.5pt] (0.6,1.55)--(6.95,1.55);
\node[colSOCP,align=center] at (4.55,1.10){\scriptsize MMSE manifold: \emph{iso-rate} (Lemma~\ref{lem:sep})};
\fill[colRZF] (1.3,1.55) circle (2.3pt);
\node[colRZF,anchor=south east] at (1.45,1.62){\scriptsize $\Wmat_0$: peaky};
\fill[colSOCP] (6.0,1.55) circle (2.3pt);
\node[colSOCP,anchor=south west] at (5.85,1.62){\scriptsize $\Wmat_{\rm GIM}$: flat};
\draw[->,colSOCP,line width=1pt] (1.7,1.68) to[bend left=12] (5.6,1.68);
\node[colSOCP,anchor=south] at (3.65,1.93){\scriptsize zero rate cost};
\end{tikzpicture}
\vspace{-0.2cm}
\caption{Why the per-antenna profile is a free design dimension on the MMSE
baseline. The horizontal axis is the null-space coordinate that reshapes the
per-antenna power profile; the vertical axis is the rate, set by the effective
channel. On the MMSE/RZF baseline the effective channel, and hence every SINR and
the sum rate, is constant along the manifold (Lemma~\ref{lem:sep}), so the profile
is reshaped from peaky at $\Wmat_0$ to flat at $\Wmat_{\rm GIM}$ at zero rate cost.
On a ZF-baseline the same coordinate moves the rate, so shaping trades
performance.}
\label{fig:concept}
\end{figure}

\noindent 
\textbf{Contributions.} This paper makes the following contributions:
\begin{itemize}
\item[\textbf{C1}] \emph{Rate-invariant manifold and a zero-cost shaping theorem}
  (Sec.~\ref{sec:manifold}). We formalise the SINR-invariant precoder manifold of
  the MMSE/RZF baseline and prove (Theorem~\ref{thm:manifold}) that any convex
  nondecreasing functional of the per-antenna power profile is minimised over it at
  zero rate cost, by a convex program whose optimum obeys an active-set balance condition,
  with full equalisation when the null space admits it.
\item[\textbf{C2}] \emph{The GIM precoder: one algorithm, three instances} (Secs.~\ref{sec:precoder},
  \ref{sec:ee}). Minimising the peak per-antenna power serves PAPC feasibility,
  profile flatness, and amplifier efficiency with a single solver. Heterogeneous
  per-antenna budgets are handled by a weighting that preserves convexity.
\item[\textbf{C3}] \emph{Energy efficiency head-to-head with flat precoding}
  (Sec.~\ref{sec:ee}). Under the Doherty PA model of~\cite{sohrabi2025flat}, the
  design attains the flatness and amplifier right-sizing of flat precoding at zero
  rate cost, at the baseline's exact sum rate, and, under right-sized PAs, is more
  energy efficient than both conventional and flat WMMSE across the tested array
  sizes (Fig.~\ref{fig:head2head}).
\item[\textbf{C4}] \emph{Large-array scaling law} (Sec.~\ref{sec:scaling}). The
  reduction is bounded by the baseline peak-to-average ratio, whose excess over one
  grows only logarithmically with the antenna count, while the null-space dimension
  grows linearly and keeps the reduction realisable. The gain therefore persists but
  grows slowly (Fig.~\ref{fig:scaling}).
\item[\textbf{C5}] \emph{A partial channel-state-information (CSI) leakage law, and channel-law robustness}
  (Sec.~\ref{sec:robust}). The zero-rate-cost property is an algebraic identity,
  hence exact under spatially correlated and line-of-sight (LoS) channels. Under
  imperfect CSI we derive an exact leakage identity (Prop.~\ref{prop:csi}): the
  shaping's entire sensitivity to the channel-estimation error is that error
  projected through the shaping correction, so the additional penalty it carries
  over the conventional precoder is of second order in the error and controlled by
  the shaping energy, which bounds the robustness and points to a robust design
  (Fig.~\ref{fig:robust}).
\item[\textbf{C6}] \emph{A scalable solver} (Sec.~\ref{sec:precoder}). A projected
  null-space subgradient realises the design at a per-iteration cost linear in the
  array size, with no dense square matrix, and tracks a per-trial second-order cone
  program~\cite{boyd2004convex,cvx,gb08,garstka2021cosmo} benchmark.
\end{itemize}
The remainder is organised as follows. Section~\ref{sec:model} states the model and
develops the rate-invariant manifold and the shaping theorem.
Section~\ref{sec:precoder} gives the precoder, the solver, and the asymptotic
limits. Section~\ref{sec:ee} treats EE and the large-array scaling
law. Section~\ref{sec:robust} analyses robustness to correlated, LoS, and
imperfect-CSI channels. Section~\ref{sec:num} reports the numerical
study and Sec.~\ref{sec:conclusion} concludes.
\begin{table}[t]
\centering
\caption{Positioning Against the Closest Prior Lines}
\label{tab:sota}
\scriptsize
\renewcommand{\arraystretch}{1.15}
\setlength{\tabcolsep}{3pt}
\begin{tabular}{@{}p{2.45cm}p{2.1cm}p{2.9cm}@{}}
\toprule
\textbf{Line} & \textbf{Baseline / object} & \textbf{Rate cost of shaping} \\
\midrule
ZF null-space throughput~\cite{kaviani2011optimal} & ZF, throughput & objective \emph{moves}: shaping trades rate \\
Null-space PAPR~\cite{suzuki2018papr} & ZF, PAPR & heuristic, no peak certificate \\
Per-antenna QoS WMMSE~\cite{chi2023qos} & rate-coupled & profile coupled to rate objective \\
Flat precoding~\cite{sohrabi2025flat} & constrained WMMSE/ZF & pays a few \% rate \\
\textbf{This work} & \textbf{MMSE manifold} & \textbf{zero rate cost (invariant)} \\
\bottomrule
\end{tabular}
\end{table}
\begin{table}[t]
\centering
\caption{Principal Notation}
\label{tab:notation}
\footnotesize
\renewcommand{\arraystretch}{1.05}
\setlength{\tabcolsep}{3pt}
\begin{tabular}{@{}lp{6.0cm}@{}}
\toprule
\textbf{Symbol} & \textbf{Meaning} \\
\midrule
$\Hmat\in\CC^{K\times M}$ & Channel matrix; $\rank(\Hmat){=}K$ a.s. \\
$\Wmat\in\CC^{M\times K}$ & Precoding matrix \\
$\sigma^2$ & Noise variance per receiver \\
$\gamma_k,\bar\gamma_k$ & SINR of user $k$; its target \\
$P_m$, $P_0{=}\sum_m P_m$ & Per-antenna budget at port $m$; total budget \\
$p_k$, $\bP{=}\diag\{p_k\}$ & Per-user power; its diagonal matrix \\
$\Hmat^\dagger{=}\Hmat^H(\Hmat\Hmat^H)^{-1}$ & Right pseudo-inverse \\
$\bOmega{=}\bm{I}_M-\Hmat^\dagger\Hmat$ & Projector onto $\ker(\Hmat)$ \\
$\bPhi\in\CC^{M\times K}$ & Null-space coordinate \\
$\Wmat_0$ & Rate-bearing baseline (RZF/MMSE) \\
$\Wmat(\bPhi){=}\Wmat_0{+}\bOmega\bPhi$ & Rate-invariant manifold member \\
$\bm{\Xi}{=}\bOmega\bPhi$ & Physical null-space correction \\
$f_m(\bPhi){=}[\Wmat\Wmat^H]_{mm}$ & Per-antenna power at port $m$ \\
$\bm f,\bar f,f_{\max},\rho$ & Profile; its mean, peak, peak-to-avg.\ ratio \\
$\Jfun(\cdot)$ & Convex per-antenna profile functional \\
$\tau^\star{=}\min_{\bPhi}\max_m f_m$ & Optimal peak per-antenna power \\
$\mathcal A$ & Active (peak) antenna set at the optimum \\
$\bLambda{=}\diag\{\lambda_k\}$ & SINR (KKT) multipliers \\
$\zmat{=}\bm I_M{+}\tfrac1{\sigma^2}\Hmat^H\bLambda\Hmat$ & Regularised Gram matrix \\
$S_k,I_k$ & Signal, interference terms of user $k$ \\
$c$ (see \eqref{eq:common_scale}) & Common SINR-restoring scale \\
$R$ & Sum rate (bits/s/Hz) \\
$\eta_m,P_{\rm sat},P_{\rm AE}$ & PA efficiency; saturation, circuit power \\
$\Hmat{=}\widehat\Hmat{+}\bm E$, $\tau^2$ & Estimate $\widehat\Hmat$; error $\bm E{\sim}\CN(\bm0,\tau^2\bm I)$ \\
$\widehat\bOmega,\widehat{\bm\Xi}$ & Estimated projector and correction \\
$\kappa,\bm R$ & Rician $\kappa$-factor; Tx correlation \\
\bottomrule
\end{tabular}
\end{table}
\section{System Model and Rate-Invariant Shaping}
\label{sec:model}
\emph{Notation.} Bold upper and lower case denote matrices and vectors. The
superscripts $(\cdot)^H$ and $(\cdot)^\dagger$ denote the conjugate transpose and
the right pseudo-inverse. $[\bm{A}]_{mm}$ is the $(m,m)$ entry, $\bm{e}_m$ the
$m$-th canonical basis vector, and $\|\cdot\|$, $\|\cdot\|_F$ the Euclidean and
Frobenius norms. Table~\ref{tab:notation} collects all symbols.

We consider a single-cell multi-user downlink with $M$ base-station (BS) antennas
serving $K$ users, $M{\ge}K$. The main development takes single-antenna users and the
multi-user multiple-input single-output (MU-MISO) model (the multi-antenna-user
MU-MIMO extension is addressed in Remark~\ref{rem:mimo}). The received signal is
$\bm{y}{=}\Hmat\Wmat\bm{x}{+}\bm{z}$ with
$\mathbb{E}[\bm{x}\bm{x}^H]{=}\bm{I}_K$ and
$\bm{z}{\sim}\CN(\bm0,\sigma^2\bm{I}_K)$. The framework spans four settings and
states which results cover each. The channel is i.i.d.\ Rayleigh unless stated
otherwise (spatially correlated and line-of-sight channels are treated in
Sec.~\ref{sec:robust}). Channel state information (CSI) at the BS is perfect unless
stated otherwise (partial CSI is treated in Sec.~\ref{sec:robust}). The
per-antenna budgets $\{P_m\}$ are either homogeneous (a common $P$) or
heterogeneous, and the budget-aware design for heterogeneous $P_m$ is given in
Sec.~\ref{sec:precoder} and quantified in Sec.~\ref{sec:num}. In the i.i.d.\ case
$H_{km}{\sim}\CN(0,1)$, so $\rank(\Hmat){=}K$ almost surely, and every a.s.\
statement below holds under any law absolutely continuous with respect to the
Lebesgue measure on $\CC^{K\times M}$. The SINR of user $k$ is:
\begin{equation}
\gamma_k(\Wmat)=\frac{|\hk^H\wk|^2}{\sum_{i\neq k}|\hk^H\bm{w}_i|^2+\sigma^2},
\label{eq:sinr}
\end{equation}
where $\hk^H$ is row $k$ of $\Hmat$ and $\wk$ column $k$ of $\Wmat$. Antenna $m$
obeys $[\Wmat\Wmat^H]_{mm}{\le}P_m$. We study the design of $\Wmat$ that meets
SINR targets $\{\bar\gamma_k\}$ while shaping the per-antenna power profile
$\bm{f}(\Wmat){=}\big([\Wmat\Wmat^H]_{11},\dots,[\Wmat\Wmat^H]_{MM}\big)$; we refer
to this throughout as \emph{per-antenna power-profile shaping}, abbreviated
\emph{shaping}. The
canonical PAPC-feasibility objective is the minimax peak, given by:
\begin{equation}
(\mathrm{P1}):\ \min_{\Wmat}\ \max_m [\Wmat\Wmat^H]_{mm}
\quad\text{s.t.}\quad \gamma_k(\Wmat)\ge\bar\gamma_k,\ \forall k,
\label{eq:P1}
\end{equation}
but, as developed next, the same objective minimises \emph{any} convex nondecreasing
functional $\Jfun(\bm f)$, including the amplifier-efficiency surrogate of
Sec.~\ref{sec:ee}. 
\begin{figure}[t]\centering
\begin{tikzpicture}[font=\footnotesize]
\begin{axis}[width=0.97\columnwidth,height=4.0cm,
  xlabel={Output back-off $P_{\rm sat}-P_{\rm out}$ (dB)},
  xlabel style={yshift=3pt},
  ylabel={Drain efficiency $\eta$ (\%)},
  xmin=0,xmax=14,ymin=0,ymax=62,
  xtick={0,2,4,6,8,10,12,14},ytick={0,25,50},
  tick label style={font=\scriptsize},label style={font=\footnotesize},clip=false]
\addplot[draw=none,fill=colGIM!8,forget plot] coordinates{(0,0)(6,0)(6,62)(0,62)}\closedcycle;
\addplot[colGIM,line width=1.1pt,domain=0:14,samples=140,forget plot]{50*10^(-max(x-6,0)/20)};
\addplot[gray,densely dashed,forget plot] coordinates{(0,50)(14,50)};
\node[black,anchor=east,font=\scriptsize] at (axis cs:13.8,45){$\eta_{\max}{=}50\%$};
\node[anchor=south,font=\scriptsize] at (axis cs:9.5,48){Doherty PA model~\cite{sohrabi2025flat}};
\addplot[colGIM,only marks,mark=square*,mark size=2.2,forget plot] coordinates{(2,50)};
\node[colGIM,anchor=south,font=\scriptsize,align=center] at (axis cs:2,30){GIM / flat\\(this work)};
\addplot[colRZF,only marks,mark=*,mark size=2.2,forget plot] coordinates{(9,35.4)};
\node[colRZF,anchor=west,font=\scriptsize,align=left] at (axis cs:8.0,22){conventional\\(peaky)};
\draw[->,colSOCP,line width=0.9pt] (axis cs:8.3,37.5) to[bend left=16] (axis cs:3.0,49);
\node[colSOCP,font=\scriptsize,anchor=north] at (axis cs:5.9,35){flatten $\Rightarrow$ right-size};
\end{axis}
\end{tikzpicture}
\caption{The adopted two-stage Doherty PA model~\cite{sohrabi2025flat}: drain efficiency versus output
back-off, with peak efficiency $\eta_{\max}{=}50\%$ held over a $6$\,dB window near
saturation and a $20$\,dB/decade roll-off beyond. A peaky conventional profile drives
the worst antenna deep into back-off at low $\eta$; flattening the profile lets the
array be right-sized so every port sits near the high-efficiency plateau---obtained
in our work, at zero rate cost.}
\label{fig:doherty}
\end{figure}
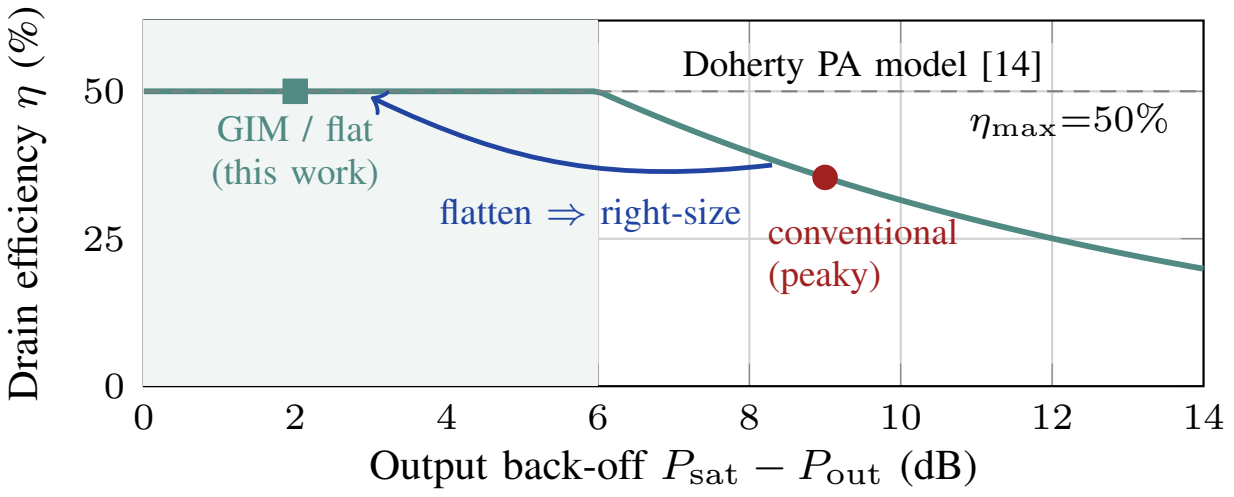
\subsection{The rate-invariant manifold}
\label{sec:manifold}
\noindent\emph{Generalized-inverse family.} For full row-rank $\Hmat$ every right
inverse is $\Hmat^\dagger{+}\bOmega\bPhi$, for a free parameter
$\bPhi{\in}\CC^{M\times K}$~\cite{wiesel2008}, with
$\bOmega{=}\bm{I}_M{-}\Hmat^\dagger\Hmat$ projecting onto $\ker(\Hmat)$ and
$\Hmat\bOmega{=}\bm0$. For any baseline $\Wmat_0$ with $\Hmat\Wmat_0$ invertible,
and the same free parameter $\bPhi{\in}\CC^{M\times K}$, define the family as:
\begin{equation}
\Wmat(\bPhi)=\Wmat_0+\bOmega\bPhi,\qquad \bm{\Xi}\triangleq\bOmega\bPhi\in\ker(\Hmat),
\label{eq:family}
\end{equation}
where $\bPhi$ is the null-space coordinate that parametrises the family and
$\bm{\Xi}$ is the physical correction it induces in $\ker(\Hmat)$.
\begin{lemma}[Separation principle]
\label{lem:sep}
Let $\rank(\Hmat){=}K$ and $\Hmat\Wmat_0$ be invertible. Then for all $\bPhi$,
$\Hmat\Wmat(\bPhi){=}\Hmat\Wmat_0$, so every user SINR \eqref{eq:sinr} is
independent of $\bPhi$. \emph{Proof:} See Appendix~\ref{app:sep}.
\end{lemma}
\noindent The set $\Mcal{=}\{\Wmat_0{+}\bOmega\bPhi:\bPhi{\in}\CC^{M\times K}\}$
is the \emph{rate-invariant manifold}, an affine subspace on which the entire rate
vector is constant and only the per-antenna profile varies. Fig.~\ref{fig:concept}
shows the mechanism. The manifold is iso-rate by Lemma~\ref{lem:sep}, so moving along
it reshapes the profile from peaky to flat at no rate cost. Prior null-space work
instead maximised the rate along this freedom under the per-antenna constraint,
coupling the shaping to the rate; here the rate is held at the MMSE targets and the
freedom is spent entirely on the profile. Expanding
$f_m(\bPhi){=}\|\bm{e}_m^T(\Wmat_0{+}\bOmega\bPhi)\|^2$ gives:
\begin{align}
f_m(\bPhi)&=[\Wmat_0\Wmat_0^H]_{mm}+[\bOmega\bPhi\bPhi^H\bOmega^H]_{mm}\nonumber\\
&\quad+2\,\Re\{[\Wmat_0\bPhi^H\bOmega^H]_{mm}\}.
\label{eq:decomp}
\end{align}
Under a total-power objective the \emph{trace} cross term vanishes for any
baseline with columns in $\mathrm{Range}(\Hmat^H)$ (both ZF and RZF), recovering
pseudo-inverse optimality \cite{wiesel2008}; but the \emph{per-antenna} cross term
in \eqref{eq:decomp} is nonzero a.s., so $\bPhi$ can reduce a given $f_m$ with no
SINR penalty. This is the lever the manifold provides.
\begin{theorem}[Zero rate cost convex shaping]
\label{thm:manifold}
Let $\rank(\Hmat){=}K{<}M$ and let $\Jfun{:}\mathbb{R}^M_{+}{\to}\mathbb{R}$ be convex
and nondecreasing in each argument. Then:
\emph{(i)} the shaping problem
$\min_{\bPhi}\Jfun\big(\bm f(\bPhi)\big)$ is convex in $\bPhi$ and its optimum is
attained in the physical correction $\bm{\Xi}{=}\bOmega\bPhi$; its value is
achieved at zero rate cost (all SINRs equal those of $\Wmat_0$, by
Lemma~\ref{lem:sep}). \emph{(ii)} For $\Jfun(\bm f){=}\max_m f_m$ the optimum
$\tau^\star$ satisfies the active-set balance
$\bm0{\in}\mathrm{conv}\{\nabla_{\bPhi}f_m(\bPhi^\star){:}m{\in}\mathcal A\}$ with
$\mathcal A{=}\{m{:}f_m(\bPhi^\star){=}\tau^\star\}$, and full equalisation
($f_m{\equiv}\tau^\star$) holds when the corresponding quadratic feasibility system
is solvable, which the free-parameter count $2(M{-}K)K$ renders increasingly likely
as $M{-}K$ grows. \emph{(iii)}
A strictly improving $\bPhi^\star{\ne}\bm0$ exists a.s.\ whenever
$\bm{e}_m{\notin}\mathrm{Range}(\Hmat^H)$ and $\bm{e}_m^T\Wmat_0{\ne}\bm0$
$\forall m$. \emph{Proof:} See Appendix~\ref{app:manifold}.
\end{theorem}
\noindent Theorem~\ref{thm:manifold} is the paper's core result: (i)--(iii) make the
shaping convex, zero-cost, minimax-flat-optimal, and strictly improvable a.s.
\emph{The per-antenna profile is thus a free design dimension}, orthogonal to rate.
The nondecreasing hypothesis
covers the objectives of interest here: the peak $\Jfun{=}\max_m f_m$ (PAPC
feasibility, P1), the weighted peak $\max_m f_m/P_m$ (heterogeneous budgets), and
the $\ell_p$ norms of the profile. Minimising the peak also flattens the profile
and, under right-sized amplifiers, lowers the required saturation power, so it
serves the flatness and EE aims that are described in~Sec.~\ref{sec:ee}.
\begin{remark}[Chebyshev equioscillation and MMF]
\label{rem:cheby}
The peak instance is an $L^\infty$ (Chebyshev) problem on the profile, and the
active-set balance of Theorem~\ref{thm:manifold}(ii) is its minimax optimality
condition. When the null space admits full equalisation ($f_m{\equiv}\tau^\star$),
every active port rides a common ceiling---the one-sided, magnitude analog of
Chebyshev equioscillation (all active ports at one level, without the sign
alternation of the classical theorem), in the area of equiripple filter
design~\cite{parksmcclellan1972,cheney1966}. That profile is then also the MMF
(egalitarian) allocation: no port's load can be lowered without raising another. So
minimax flatness and MMF coincide in this attainable regime (reached at zero rate cost); where equalisation is not attainable the minimax optimum pins
only the active set and the two can differ.
\end{remark}
\begin{remark}[Scope of the functional]
\label{rem:instances}
Theorem~\ref{thm:manifold} requires $\Jfun$ \emph{nondecreasing}, because each
$f_m$ is a convex quadratic rather than affine. The variance
$\sum_m(f_m{-}\bar f)^2$ is not nondecreasing and need not be convex in $\bPhi$, so
flatness is pursued here by minimising the peak, which the solver implements
directly (not by minimising the variance).
\end{remark}
\begin{remark}[Multi-antenna users]
\label{rem:mimo}
For users with $L$ receive antennas, $\Hmat{\in}\CC^{LK\times M}$ and
$\Hmat\bOmega{=}\bm0$ still gives Lemma~\ref{lem:sep}; the manifold and
Theorem~\ref{thm:manifold} carry over verbatim with $K{\mapsto}LK$, the only
change being the richer effective channel. The null space is nonempty while
$M{>}LK$.
\end{remark}
\section{The GIM Precoder and Solver}
\label{sec:precoder}
\subsection{RZF/MMSE baseline}
The SINR-constrained power-minimising beamformer satisfies the
KKT condition \cite{bjornson2014optimal} with SINR multipliers $\bLambda{=}\diag\{\lambda_k\}$:
\begin{equation}
\wk^\star=\sqrt{p_k}\,\frac{\zmat^{-1}\hk}{\|\zmat^{-1}\hk\|},\qquad
\zmat=\bm{I}_M+\tfrac1{\sigma^2}\Hmat^H\bLambda\Hmat,
\label{eq:kkt}
\end{equation}
and a coupled fixed point in $\{\lambda_k,p_k\}$. Problem (P1) is \emph{not} solved by \eqref{eq:kkt}: its
epigraph carries per-antenna multipliers and is addressed on the manifold. We take
the representative member $\bLambda{=}\bm I_K$ (regularisation $\sigma^2$) so:
\begin{equation}
\Wmat_0=\Wmat_{\rm RZF}=\Hmat^H\big(\bm I_K+\tfrac1{\sigma^2}\Hmat\Hmat^H\big)^{-1}\bP^{1/2},
\label{eq:rzf}
\end{equation}
whose columns lie in $\mathrm{Range}(\Hmat^H)$, and shape the profile within its
manifold, $\Wmat_{\rm GIM}{=}\Wmat_{\rm RZF}{+}\bOmega\bPhi^\star$. By
Lemma~\ref{lem:sep} every user SINR~\eqref{eq:sinr} equals that of the baseline
$\Wmat_{\rm RZF}$ in~\eqref{eq:rzf}, unchanged by the shaping $\bPhi^\star$.
\begin{algorithm}[t]
\caption{Rate-invariant per-antenna shaping}
\label{alg:gim}
\begin{algorithmic}[1]
\REQUIRE $\Hmat$; baseline $\Wmat_{\rm RZF}$ \eqref{eq:rzf}; weights $\{a_m\}$
  ($a_m{=}1$ for peak, $a_m{=}1/P_m$ for budgets); steps $T$, schedule $\eta_s$
\STATE $\bm\Xi\leftarrow\bm0$;\ $\bm\Xi^\star\leftarrow\bm0$;\
  $f^\star\leftarrow\max_m a_m\|\bm e_m^T\Wmat_{\rm RZF}\|^2$
\FOR{$s=0,\dots,T-1$}
  \STATE $\Wmat\leftarrow\Wmat_{\rm RZF}+\bm\Xi$;\
    $m_s\leftarrow\argmax_m a_m\|\bm e_m^T\Wmat\|^2$
  \STATE $\bm o\leftarrow\bm e_{m_s}-\Hmat^H(\Hmat\Hmat^H)^{-1}(\Hmat\bm e_{m_s})$
    \COMMENT{\scriptsize $\bOmega\bm e_{m_s}$, $O(MK)$}
  \STATE $\bm\Xi\leftarrow\bm\Xi-\eta_s\,a_{m_s}\,\bm o\,(\bm e_{m_s}^T\Wmat)$
  \STATE \textbf{if} $\max_m a_m\|\bm e_m^T(\Wmat_{\rm RZF}{+}\bm\Xi)\|^2<f^\star$
    \textbf{then} $\bm\Xi^\star{\leftarrow}\bm\Xi$, update $f^\star$
\ENDFOR
\STATE $\Wmat_{\rm GIM}\leftarrow\sqrt{c^2}\,(\Wmat_{\rm RZF}+\bm\Xi^\star)$,\
  $c^2$ from \eqref{eq:common_scale}
\ENSURE $\Wmat_{\rm GIM}$
\end{algorithmic}
\end{algorithm}
\subsection{QoS restoration and the common scale}
After shaping, a single scalar $c$ restores the targets. With
$S_k{=}|\hk^H\wk|^2$ and $I_k{=}\sum_{i\ne k}|\hk^H\bm w_i|^2$, requiring
$\gamma_k(c\Wmat){\ge}\bar\gamma_k$ for all $k$ yields:
\begin{equation}
c^2=\max\Big\{1,\ \max_k\frac{\bar\gamma_k\,\sigma^2}{S_k-\bar\gamma_k I_k}\Big\},
\qquad S_k>\bar\gamma_k I_k.
\label{eq:common_scale}
\end{equation}
Equation~\eqref{eq:common_scale} is exact, the binding user setting $c$, and at the
KKT operating point $c{=}1$. Because $\Hmat\Wmat_{\rm GIM}{=}\Hmat\Wmat_{\rm RZF}$,
the pairs $(S_k,I_k)$ and hence $c$ coincide for the baseline and every manifold
member, so $c$ \emph{cancels} in any per-antenna power ratio between them: the
shaping gain is independent of the SINR operating point (Fig.~\ref{fig:head2head}).
The first-order form $c^2{\approx}\max_k\bar\gamma_k/\gamma_k$ matches
\eqref{eq:common_scale} only as $I_k{\to}0$ (ZF); we use the exact form.
\subsection{Asymptotic behaviour}
Both limits are taken \emph{under PAPC}: the baseline direction converges while the
null-space correction $\bm{\Xi}^\star$ persists, so the shaped precoder does not
collapse to the baseline.
\begin{proposition}[Low-SNR and large-array limit]
\label{prop:mrt}
As $\sigma^2{\to}\infty$, $\Wmat_{\rm GIM}$ converges to the GIM-shaped
maximum-ratio-transmission (MRT) precoder, that is, the manifold design built on
the MRT baseline $\Hmat^H\bP^{1/2}$. In the joint limit with $M,K{\to}\infty$ at
fixed ratio $M/K$, it approaches plain MRT. For fixed $K$ the baseline
peak-to-average ratio diverges as $\Theta(\log M)$, so the correction persists and
plain MRT is not reached. \emph{Proof:} See Appendix~\ref{app:asym}.
\end{proposition}
\begin{proposition}[High-SNR limit]
\label{prop:zf}
As $\sigma^2{\to}0$, $\Wmat_{\rm GIM}$ converges to a ZF precoder, with
$\Hmat\Wmat_{\rm GIM}$ tending to a diagonal, but \emph{not} to the pseudo-inverse.
The null-space correction persists, so the limit is the minimum-peak-power
zero-forcing precoder within the manifold. \emph{Proof:} See Appendix~\ref{app:asym}.
\end{proposition}
\noindent The two limits locate the
design between MRT and ZF. In both, the rate-invariant correction survives,
because the per-antenna cross term that it exploits is non-zero for the MRT and ZF
baselines alike.
\subsection{Algorithm and heterogeneous budgets}
The peak instance is a convex nonsmooth minimax
(Theorem~\ref{thm:manifold}(ii)). Rather than an $O(M^{3.5})$ second-order cone
program (SOCP)~\cite{boyd2004convex,cvx,gb08,garstka2021cosmo} we run a null-space subgradient descent
(Algorithm~\ref{alg:gim}). Writing $\bm\Xi{=}\bOmega\bPhi$ and using the implicit
projector $\bOmega\bm e_m{=}\bm e_m{-}\Hmat^H(\Hmat\Hmat^H)^{-1}(\Hmat\bm e_m)$,
each step costs $O(MK)$ with no $M{\times}M$ matrix, so the solver scales to
thousands of antennas. The square-summable step schedule
$\eta_s{=}\eta_0/(s{+}1)^p$, $p{\in}(\tfrac12,1]$, gives best-iterate convergence
to the subproblem optimum \cite{boyd2003subgradient,razaviyayn2013unified}, and a
fixed budget tracks the paired per-trial SOCP to the accuracy reported in
Sec.~\ref{sec:num}. Heterogeneous budgets $\{P_m\}$ are handled by the weighted
peak $\min_{\bPhi}\max_m f_m(\bPhi)/P_m$, that is, the substitution
$\bm e_m^T\Wmat{\mapsto}P_m^{-1/2}\bm e_m^T\Wmat$, which stays convex quadratic. Its
optimum $\rho^\star{\le}1$ certifies PAPC feasibility under arbitrary per-antenna
budgets, the truly per-antenna constraint. This is the minimum peak \emph{within the
fixed MMSE manifold}---a sufficient feasibility certificate---rather than the global
minimiser of (P1) over all precoders, whose characterisation we leave open. The gain
this budget awareness buys over a common-budget design is quantified in
Sec.~\ref{sec:num}.
\begin{figure}[tb]
\centering
\begin{tikzpicture}
\begin{axis}[
  width=0.97\columnwidth, height=4.5cm,
  xlabel={\scriptsize SINR target $\bar{\gamma}$ (dB)},
  xlabel style={yshift=5pt},
  ylabel={\scriptsize Peak per-antenna power (dB)},
  xmin=0, xmax=20, ymin=-13, ymax=10,
  legend style={font=\scriptsize, draw=none, fill=none,
        fill opacity=0.9, text opacity=1,
        at={(0.0,0.99)}, anchor=north west, row sep=-2pt},
  legend cell align=left,
  title={\scriptsize $M\!=\!16$, $K\!=\!4$, 30\% PAPC imbalance, $N_{\rm MC}\!=\!1500$}
  ]

\addplot[colRZF,thick,dashed,mark=none] coordinates {
 (0,-8.928) (2,-8.969) (4,-8.885) (6,-7.68) (8,-5.579) (10,-3.627) (12,-1.535) (14,0.479) (16,2.748) (18,5.196) (20,8.17)};
\addlegendentry{RZF}

\addplot[colWMMSE,thick,dotted,mark=diamond*,mark size=2.3] coordinates {
 (0,-8.978) (2,-8.898) (4,-7.813) (6,-6.232) (8,-4.339) (10,-2.528) (12,-0.518) (14,1.4) (16,3.482) (18,5.644) (20,8.374)};
\addlegendentry{WMMSE}

\addplot[colGIM,thick,solid,mark=square,mark size=1.8] coordinates {
 (0,-11.709) (2,-11.712) (4,-11.647) (6,-10.442) (8,-8.358) (10,-6.408) (12,-4.313) (14,-2.258) (16,-0.019) (18,2.372) (20,5.312)};
\addlegendentry{GIM (proposed)}

\addplot[colSOCP,only marks,mark=diamond,mark size=3.6,line width=1.4pt,mark options={solid,line width=1.4pt}] coordinates {
 (0,-11.713) (4,-11.651) (8,-8.362) (12,-4.317) (16,-0.023) (20,5.308)};
\addlegendentry{SOCP opt.}

\addplot[colGIM,fill=colGIM,fill opacity=0.08,draw=none,forget plot] coordinates {
 (0,-8.928) (2,-8.969) (4,-8.885) (6,-7.68) (8,-5.579) (10,-3.627) (12,-1.535) (14,0.479) (16,2.748) (18,5.196) (20,8.17)
 (20,5.312) (18,2.372) (16,-0.019) (14,-2.258) (12,-4.313) (10,-6.408) (8,-8.358) (6,-10.442) (4,-11.647) (2,-11.712) (0,-11.709)}
 \closedcycle;
\end{axis}
\end{tikzpicture}
\vspace{-0.25cm}
\caption{Peak per-antenna power versus the SINR target $\bar{\gamma}$. GIM
(green, squared marker) runs parallel to the pseudo-inverse RZF (dashed) at a constant reduction,
below WMMSE (gray) throughout, and coincides with the paired SOCP optimum (diamond). The
shaded band is the realized reduction.}
\label{fig:peak}
\end{figure}
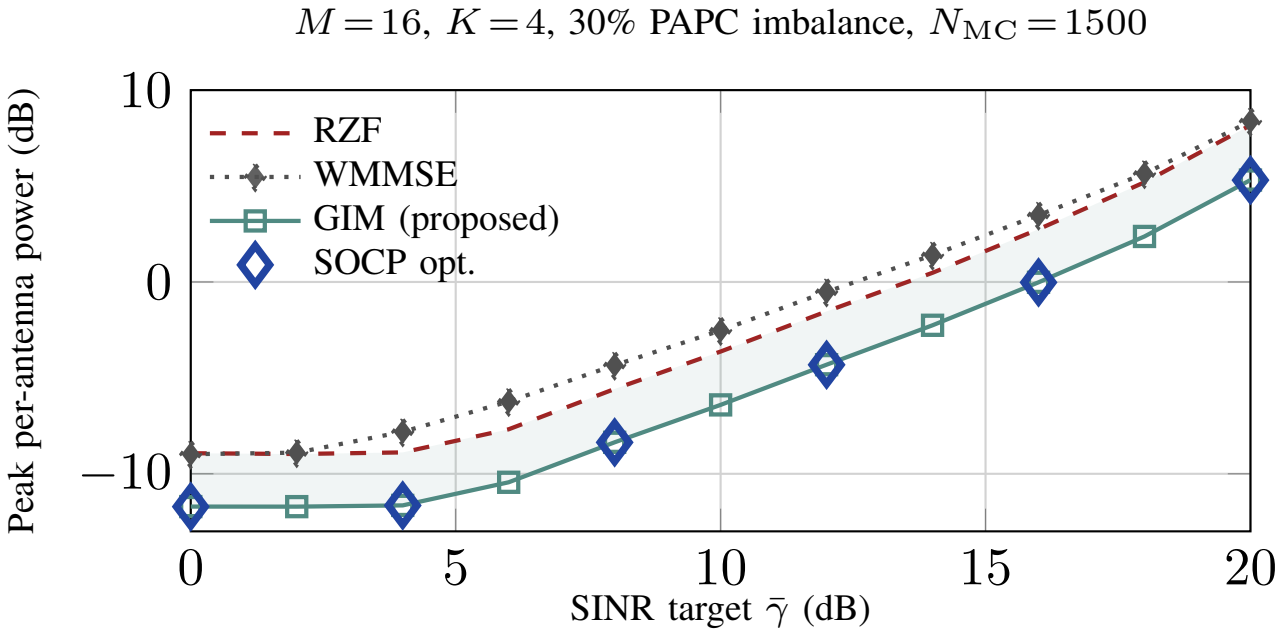
\begin{figure}[tb]
\centering
\begin{tikzpicture}
\begin{axis}[
  width=0.97\columnwidth, height=4.65cm,
  xlabel={\scriptsize Antenna imbalance $\Delta/(P_0/M)$ (\%)},
    xlabel style={yshift=5pt},
  ylabel={\scriptsize Infeasibility probability},
  xmin=0, xmax=50, ymin=0, ymax=1.0,
  legend style={font=\scriptsize, draw=none, fill=none,
        fill opacity=0.9, text opacity=1,
        at={(0.0,1.02)}, anchor=north west, row sep=-2pt},
 legend cell align=left,
  title={\scriptsize $M\!=\!16$, $K\!=\!4$, $\bar{\gamma}\!=\!10$\,dB, $N_{\rm MC}\!=\!1500$}]

\addplot[colRZF,thick,dashed,mark=none] coordinates {
 (0,0.225) (5,0.233) (10,0.264) (15,0.263) (20,0.275) (25,0.316) (30,0.361) (35,0.393) (40,0.441) (45,0.519) (50,0.583)};
\addlegendentry{RZF}

\addplot[colWMMSE,thick,dotted,mark=diamond*,mark size=2.3] coordinates {
 (0,0.565) (5,0.565) (10,0.571) (15,0.603) (20,0.617) (25,0.631) (30,0.693) (35,0.705) (40,0.729) (45,0.779) (50,0.82)};
\addlegendentry{WMMSE}

\addplot[colGIM,thick,solid,mark=square,mark size=1.8,
  error bars/.cd,y dir=both,y explicit,error bar style={colGIM}] coordinates {
 (0,0.0) +- (0,0.0026) (5,0.0007) +- (0,0.0031) (10,0.002) +- (0,0.0039) (15,0.002) +- (0,0.0039) (20,0.002) +- (0,0.0039) (25,0.0033) +- (0,0.0044) (30,0.008) +- (0,0.0059) (35,0.0147) +- (0,0.0074) (40,0.0393) +- (0,0.0111) (45,0.0827) +- (0,0.015) (50,0.1547) +- (0,0.0192)};
\addlegendentry{GIM (proposed)}

\addplot[colSOCP,only marks,mark=diamond,mark size=3.6,line width=1.4pt,mark options={solid,line width=1.4pt}] coordinates {
 (0,0.0) (10,0.002) (20,0.002) (30,0.008) (40,0.0393) (50,0.154)};
\addlegendentry{SOCP opt.}

\addplot[colGIM,fill=colGIM,fill opacity=0.08,draw=none,forget plot] coordinates {
 (0,0.225) (5,0.233) (10,0.264) (15,0.263) (20,0.275) (25,0.316) (30,0.361) (35,0.393) (40,0.441) (45,0.519) (50,0.583)
 (50,0.155) (45,0.083) (40,0.039) (35,0.015) (30,0.008) (25,0.003) (20,0.002) (15,0.002) (10,0.002) (5,0.001) (0,0.0)}
 \closedcycle;
\end{axis}
\end{tikzpicture}
\vspace{-0.25cm}
\caption{PAPC infeasibility probability versus budget imbalance
$\Delta/(P_0/M)$. At equal budgets the pseudo-inverse RZF (red) already violates
the per-antenna budget on about $22\%$ of channels, from intrinsic power
concentration. GIM (green, squared marker) removes essentially all violations across the
moderate-imbalance regime and coincides with the GIM-subproblem SOCP (diamond).}
\label{fig:feas}
\end{figure}
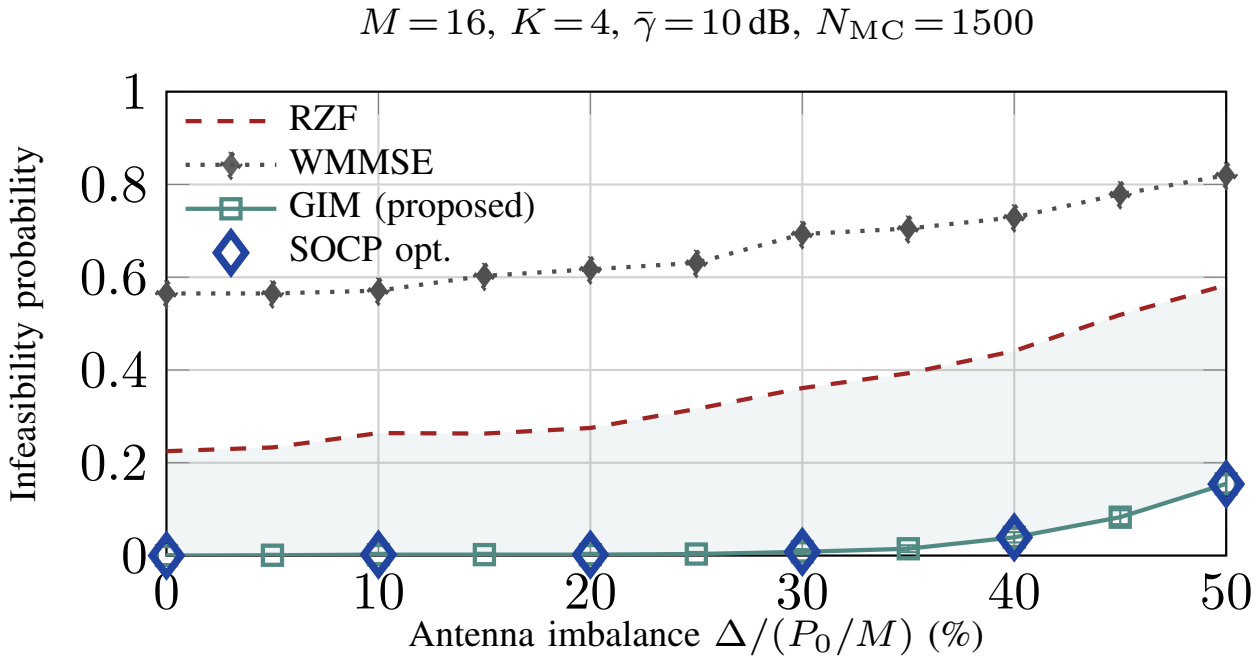
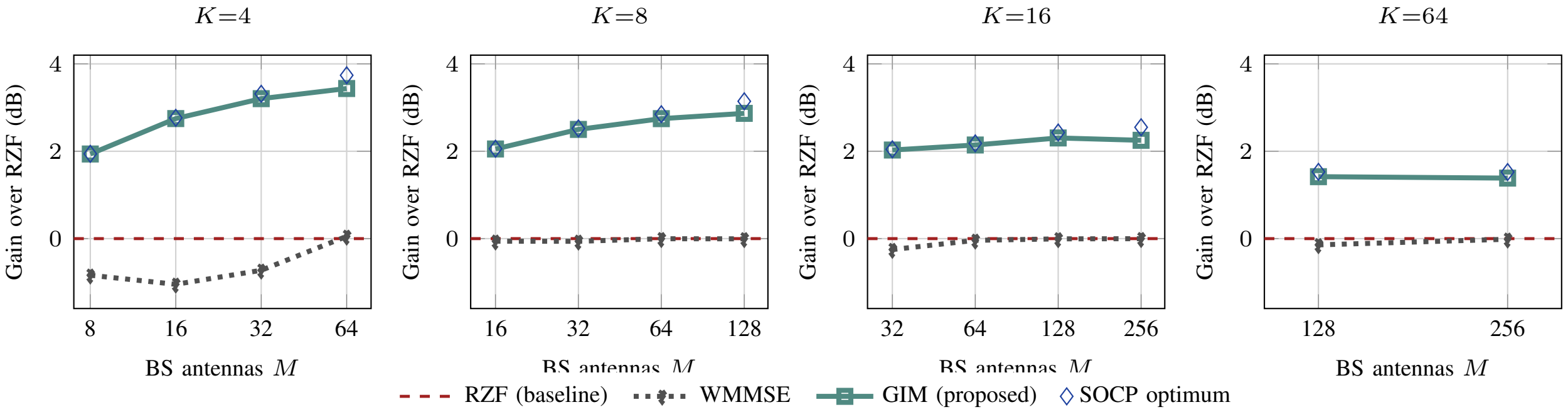
\begin{figure*}[t]\centering
\begin{tikzpicture}
\begin{groupplot}[group style={group size=4 by 1,horizontal sep=1.05cm},
  width=0.26\textwidth,height=4.25cm,
  tick label style={font=\scriptsize},label style={font=\scriptsize},
  title style={font=\scriptsize},ymin=-1.6,ymax=4.2,
  xmode=log,log basis x=10,xminorticks=false,
  ylabel={Gain over RZF (dB)},xlabel={BS antennas $M$}]
\nextgroupplot[xtick={8,16,32,64},xticklabels={8,16,32,64},title={$K{=}4$},xmin=7,xmax=78,
  legend to name=gainMleg,legend columns=4,legend cell align=left,
  legend style={draw=none,font=\scriptsize,/tikz/every even column/.append style={column sep=5pt}}]
\addplot[colRZF,dashed,line width=\lw] coordinates{(7,0)(78,0)};\addlegendentry{RZF (baseline)}
\addplot[colWMMSE,dotted,mark=diamond*,mark size=1.6,line width=1.5] coordinates{(8,-0.838)(16,-1.046)(32,-0.725)(64,0.052)};\addlegendentry{WMMSE}
\addplot[colGIM,mark=square,mark size=1.8,line width=1.5] coordinates{(8,1.937)(16,2.748)(32,3.204)(64,3.436)};\addlegendentry{GIM (proposed)}
\addplot[colSOCP,only marks,mark=diamond,mark size=2.5] coordinates{(8,1.941)(16,2.765)(32,3.315)(64,3.739)};\addlegendentry{SOCP optimum}
\nextgroupplot[xtick={16,32,64,128},xticklabels={16,32,64,128},title={$K{=}8$},xmin=13,xmax=156]
\addplot[colRZF,dashed,line width=\lw] coordinates{(13,0)(156,0)};
\addplot[colWMMSE,dotted,mark=diamond*,mark size=1.6,line width=1.5] coordinates{(16,-0.0592726501467194)(32,-0.06123854070034297)(64,-0.002554088514854335)(128,-0.004679622094496449)};
\addplot[colGIM,mark=square,mark size=1.8,line width=1.5] coordinates{(16,2.0520657119038437)(32,2.499859241268307)(64,2.7462948321811576)(128,2.8673436217800625)};
\addplot[colSOCP,only marks,mark=diamond,mark size=2.5] coordinates{(16,2.0580)(32,2.5232)(64,2.8477)(128,3.1436)};
\nextgroupplot[xtick={32,64,128,256},xticklabels={32,64,128,256},title={$K{=}16$},xmin=26,xmax=312]
\addplot[colRZF,dashed,line width=\lw] coordinates{(26,0)(312,0)};
\addplot[colWMMSE,dotted,mark=diamond*,mark size=1.6,line width=1.5] coordinates{(32,-0.25032853947713685)(64,-0.038988738119517106)(128,-0.005366054065723617)(256,-0.0016579120763125885)};
\addplot[colGIM,mark=square,mark size=1.8,line width=1.5] coordinates{(32,2.0279988166045824)(64,2.14310928599921)(128,2.3043949510156527)(256,2.2507660040928927)};
\addplot[colSOCP,only marks,mark=diamond,mark size=2.5] coordinates{(32,2.0442)(64,2.1804)(128,2.4293)(256,2.5496)};
\nextgroupplot[xtick={128,256},xticklabels={128,256},title={$K{=}64$},xmin=105,xmax=312]
\addplot[colRZF,dashed,line width=\lw] coordinates{(105,0)(312,0)};
\addplot[colWMMSE,dotted,mark=diamond*,mark size=1.6,line width=1.5] coordinates{(128,-0.1428167952248494)(256,-0.014156131940297651)};
\addplot[colGIM,mark=square,mark size=1.8,line width=1.5] coordinates{(128,1.4180648008718384)(256,1.3853573776167512)};
\addplot[colSOCP,only marks,mark=diamond,mark size=2.5] coordinates{(128,1.5284)(256,1.5242)};
\end{groupplot}
\node[anchor=north] at ($(group c2r1.south east)!0.5!(group c3r1.south west)+(0,-0.55cm)$)
  {\pgfplotslegendfromname{gainMleg}};
\end{tikzpicture}
\vspace{-0.35cm}
\caption{Peak-power gain of GIM over the pseudo-inverse RZF versus the antenna
count, for user loads $K{\in}\{4,8,16,64\}$ ($\bar\gamma{=}10$\,dB). Diamonds are the
paired per-trial second-order cone (SOCP) within-family optimum on the same channels.
In every panel the gain grows with the array with diminishing
returns---the finite-array face of the logarithmic headroom of
Prop.~\ref{prop:scaling}---and shrinks as the load $K$ grows and the null space
contracts. WMMSE yields no peak-power benefit, as expected.}
\label{fig:gainM}
\end{figure*}
\begin{figure}[t]\centering
\begin{tikzpicture}
\begin{axis}[width=0.92\columnwidth,height=4.15cm,
  xlabel={Per-antenna budget imbalance $\Delta/(P_0/M)$ (\%)},
  xlabel style={yshift=3pt},
  ylabel={Peak-power gain over RZF (dB)},
  xmin=0,xmax=50,ymin=3.0,ymax=4.5,
  legend style={font=\scriptsize,draw=gray!40,fill opacity=0.9,
    at={(0.02,0.98)},anchor=north west,row sep=-2pt},
  legend cell align=left,tick label style={font=\footnotesize},
  label style={font=\footnotesize},
  title={\scriptsize $M\!=\!32$, $K\!=\!4$, $\bar\gamma\!=\!10$\,dB}]
\addplot[colGIM!10,draw=none,forget plot] coordinates{
 (0,3.27)(10,3.28)(20,3.41)(30,3.63)(40,3.92)(50,4.29)
 (50,3.21)(40,3.21)(30,3.21)(20,3.21)(10,3.21)(0,3.21)}\closedcycle;
\addplot[colWMMSE,densely dashed,line width=\lw,mark=diamond*,mark size=1.6]
 coordinates{(0,3.21)(10,3.21)(20,3.21)(30,3.21)(40,3.21)(50,3.21)};
\addlegendentry{common budget $P$ (budget-blind)}
\addplot[colGIM,line width=\lw,mark=square*,mark size=1.6]
 coordinates{(0,3.27)(10,3.28)(20,3.41)(30,3.63)(40,3.92)(50,4.29)};
\addlegendentry{per-antenna $P_m$ (proposed)}
\end{axis}
\end{tikzpicture}
\vspace{-0.2cm}
\caption{Budget-aware gain. Minimising the budget-normalised peak
$\max_m f_m/P_m$ steers power toward the generous ports and gains over a
budget-blind common-$P$ design. 
}
\label{fig:perm}
\end{figure}
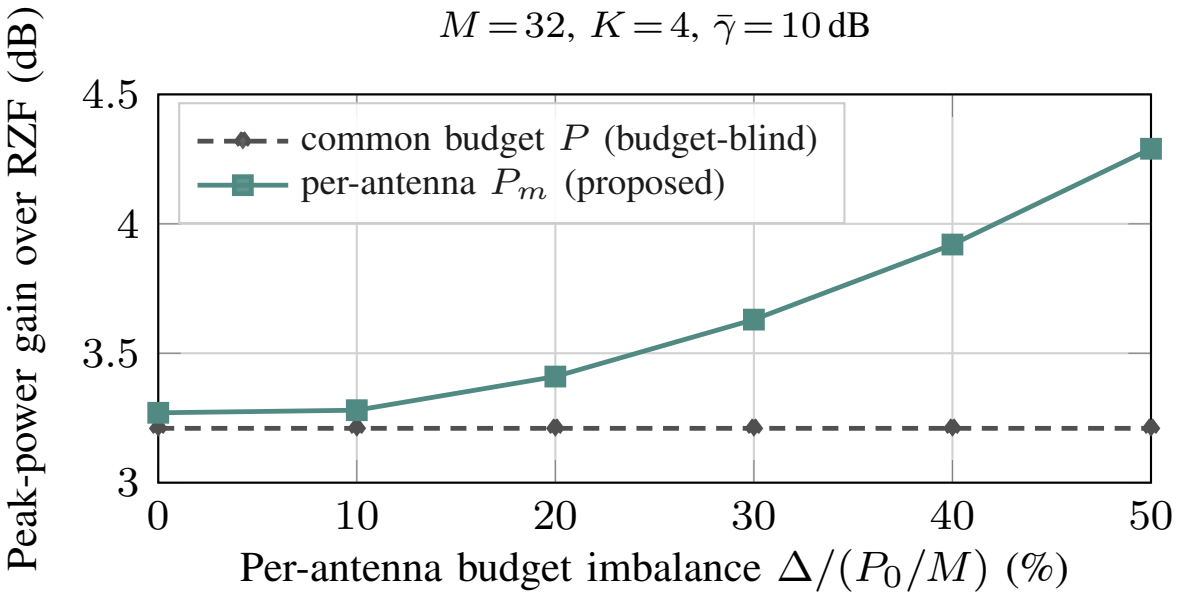
\section{Energy-Efficient Shaping and Large-Array Scaling}
\label{sec:ee}
\subsection{Amplifier model and the efficiency instance}
We adopt the two-stage Doherty gallium-nitride (GaN) model of~\cite{sohrabi2025flat} for a
like-for-like comparison. A port radiating average power $P_{\rm out}$ through a PA
of saturation power $P_{\rm sat}$ has drain efficiency
$\eta{=}\eta_{\max}10^{-(P_{\rm sat}-P_{\rm out}-6)^+/20}$, with $\eta_{\max}{=}0.5$.
With insertion loss $2$\,dB and circuit power $P_{\rm AE}$ per port, the consumed
power is $P_{\rm tot}{=}\sum_m P_{{\rm out},m}/\eta_m{+}MP_{\rm AE}$ and the energy
efficiency is ${\rm EE}{=}R/P_{\rm tot}$, with $R$ the sum rate. The efficiency lever
is the per-antenna back-off $P_{\rm sat}{-}P_{{\rm out},m}$: a PA far below saturation
is inefficient, and flattening the profile shrinks the worst-case back-off
(Fig.~\ref{fig:doherty}). Under \emph{right-sized} hardware, built with $P_{\rm sat}$
matched to the realised peak, a flatter profile lowers the common $P_{\rm sat}$ and
lets every PA operate nearer saturation. The required saturation power is then
$10\log_{10}f_{\max}$ up to a constant, a convex \emph{nondecreasing} functional of
the profile and hence an instance of Theorem~\ref{thm:manifold}, minimised on the
manifold at zero rate cost. On \emph{fixed} hardware, where $P_{\rm sat}$ is already
provisioned, the per-port consumed power $f_m/\eta_m$ is \emph{concave} in $f_m$
(efficiency rises toward $P_{\rm sat}$), outside the convex form of
Theorem~\ref{thm:manifold}, so we claim no gain there.
\subsection{Flatness for free, and the WMMSE match}
Minimising the peak over the manifold flattens the profile at zero rate cost: by
Lemma~\ref{lem:sep} the SINRs, and hence the sum rate, stay exactly those of the
conventional precoder, so flat precoding's amplifier benefit comes with the full rate
retained, as the next proposition makes precise.
\begin{proposition}[Right-sized energy-efficiency gain]
\label{prop:ee}
Let the baseline have per-antenna profile $\{f_m\}$ with mean $\bar f_0$ and peak
$f_{\max}$, and peak-to-average ratio $\rho{=}f_{\max}/\bar f_0$.\footnote{Here $\rho$
is the \emph{spatial} ratio across per-antenna average powers, not the temporal
waveform PAPR (nor nonlinear distortion, ACLR, nor EVM).} Minimising the
peak on the manifold reaches a flat level $\tau^\star$, and under right-sized PAs
reduces each required saturation power by $10\log_{10}(f_{\max}/\tau^\star)$ dB at
zero rate cost. Because the correction lies in $\ker(\Hmat)$ while $\Wmat_0$ lies
in $\mathrm{Range}(\Hmat^H)$, the total power obeys
$\sum_m f_m{=}\|\Wmat_0\|_F^2{+}\|\bm\Xi\|_F^2$, which is nondecreasing in
$\|\bm\Xi\|_F$, so $\tau^\star{\ge}\bar f_0$ and the reduction is at most
$10\log_{10}\rho$, with equality only in the degenerate case of a baseline already
flat. Against complete-flat precoding, which holds the total power fixed and
therefore reaches a slightly lower flat level but at a sum rate
$R_{\rm flat}{\le}R_0$, the manifold design retains the full rate and is more
energy efficient whenever the recovered rate factor $R_0/R_{\rm flat}$ outweighs
the modest increase in radiated power, which Sec.~\ref{sec:num} confirms. \emph{Proof:} See Appendix~\ref{app:ee}.
\end{proposition}
\noindent The mechanism is Lemma~\ref{lem:sep}'s separation: shaping lives in
$\ker(\Hmat)$, rate in $\mathrm{Range}(\Hmat^H)$, so peak-to-average headroom
becomes amplifier right-sizing at no rate loss.
\begin{remark}[The flat floor and array size]
\label{rem:flatfloor}
Complete-flat precoding holds the total power fixed, so every port radiates the
common mean and its right-sized saturation power is set by the mean alone,
independent of $M$. The conventional curve instead rises with the peak (characterised in
Prop.~\ref{prop:scaling}), while the manifold design approaches this flat floor from slightly above at zero rate cost (its
null-space correction adds a little radiated power).
\end{remark}
\subsection{Large-array scaling}
\label{sec:scaling}
The reduction is bounded by the baseline peak-to-average ratio and realised, up to
the mean increase of Prop.~\ref{prop:ee}, whenever the null space can equalise
(Theorem~\ref{thm:manifold}(ii)); its growth with the array follows
Prop.~\ref{prop:scaling}.
\begin{proposition}[Peak-to-average growth and linear degrees of freedom]
\label{prop:scaling}
Under i.i.d.\ Rayleigh fading with fixed $K$, the per-antenna load of the baseline
is, up to a common scale, a sum of $K$ exponential terms, a Gamma variate with mean
$\bar f_0{=}\Theta(K)$ and an exponential tail. Its maximum over the $M$ nearly
independent ports has expectation $\bar f_0\big(1+\Theta(\tfrac{\log M}{K})\big)$,
so the peak-to-average ratio grows as $\rho{=}1+\Theta(\tfrac{\log M}{K})$, that is,
the excess $\rho{-}1$ is logarithmic in $M$. The null-space dimension $M{-}K$ grows
linearly in $M$, so the shaping freedom stays of order $M$. For
fixed $M$, increasing $K$ concentrates the load by the law of large numbers,
driving $\rho{\to}1$, while $M{-}K$ shrinks, so the benefit decreases with the
loading $K/M$ (Fig.~\ref{fig:scaling}(b)). \emph{Proof:} See Appendix~\ref{app:scaling}.
\end{proposition}
\begin{remark}[Logarithmic excess]\label{rem:logexcess}
The dB reduction $10\log_{10}\rho{=}10\log_{10}\!\big(1+\Theta(\tfrac{\log M}{K})\big)$
grows very slowly---nearly affine in $\log M$ over the practical range
(Fig.~\ref{fig:scaling}). So more antennas supply more freedom yet the gain barely
grows: the freedom is abundant and nearly free, but the peak excess it removes grows
only logarithmically.
\end{remark}
\section{Robustness Under Correlated, LoS, and Partial CSI}
\label{sec:robust}
The separation $\Hmat\Wmat(\bPhi){=}\Hmat\Wmat_0$ is an algebraic identity in
$\Hmat$, so Lemma~\ref{lem:sep} and the zero-rate-cost property hold for every
full-rank channel; the channel model affects only the \emph{magnitude} of the
attainable shaping, not its cost. Partial CSI is the sole source of approximation.
\subsection{Correlated and line-of-sight channels (full CSI)}
\begin{proposition}[Exact invariance, channel-dependent headroom]
\label{prop:corr}
For any full-rank channel, including spatially correlated Rayleigh
$\Hmat{=}\bm G\,\bm R^{1/2}$ with transmit correlation $\bm R$ and Rician channels
with $\kappa$-factor $\kappa$ (the ratio of line-of-sight to scattered power), the
separation holds and every SINR is invariant to
$\bPhi$, so the rate cost is exactly zero. The attainable peak reduction is governed
by the baseline peak-to-average ratio $\rho$. For the covariance, array, and angle
model of Sec.~\ref{sec:num}, $\rho$ \emph{(i)} tends to increase with transmit
correlation, as power concentrates on the dominant eigendirections of $\bm R$ and
raises $f_{\max}$ (the precise effect depends on how the eigenvectors of $\bm R$
align with the antenna axes, not on its eigenvalues alone), and \emph{(ii)} tends to
one as $\kappa{\to}\infty$, as the constant-modulus steering vectors of the LoS
component load the antennas near-uniformly. \emph{Proof:} See Appendix~\ref{app:corr}.
\end{proposition}
\noindent For this model, correlation typically makes the
benefit at least as large as under i.i.d.\ fading, while a strong-LoS channel drives
the baseline toward flat, where shaping is neither needed nor
possible. Both effects are visible in Fig.~\ref{fig:robust}(a): the correlated bar
exceeds the i.i.d.\ one, and the LoS bar is the smallest. Between these limits the
benefit varies smoothly with $\kappa$.
\subsection{Partial channel state information}
Let the BS shape on an estimate $\widehat\Hmat$, with the true channel
$\Hmat{=}\widehat\Hmat{+}\bm E$. We adopt the standard independent-error model, in
which the error $\bm E$ is zero-mean with i.i.d.\ $\CN(0,\tau^2)$ entries and
independent of the estimate used in the design; here $\tau^2$
is the per-entry channel-estimation error variance, a quantity distinct from the
optimal peak level $\tau^\star$ of Sec.~\ref{sec:precoder}. Let
$\widehat\bOmega$ project onto $\ker(\widehat\Hmat)$ and
$\widehat{\bm\Xi}{=}\widehat\bOmega\bPhi$ be the realised correction, both computed
from $\widehat\Hmat$. Full CSI is the case $\bm E{=}\bm0$, for which the cost is
exactly zero.
\begin{proposition}[Exact leakage identity and second-order robustness]
\label{prop:csi}
On the true channel, the shaped precoder satisfies the exact identity:
\begin{equation}
\Hmat\Wmat(\bPhi)=\Hmat\Wmat_0+\bm E\,\widehat{\bm\Xi},
\label{eq:csi_leak}
\end{equation}
so the shaping's entire sensitivity to the CSI error is the single term
$\bm E\,\widehat{\bm\Xi}$, the error projected through the shaping correction.
Conditioned on the design, this leakage is zero-mean with mean-square energy as:
\begin{equation}
\mathbb E\big\|\bm E\,\widehat{\bm\Xi}\big\|_F^2=K\tau^2\,\|\widehat{\bm\Xi}\|_F^2,
\label{eq:csi_ms}
\end{equation}
so the mean-square leakage the shaping injects, which upper-bounds the added
interference, is $K\tau^2\|\widehat{\bm\Xi}\|_F^2$, of \emph{second} order in the
error and set by the shaping energy $\|\widehat{\bm\Xi}\|_F^2$. \emph{Proof:} See Appendix~\ref{app:csi}.
\end{proposition}
\noindent The conventional precoder itself
leaks a \emph{first}-order term $\bm E\Wmat_0$ through $\Hmat\Wmat_0$, common to any
design on $\widehat\Hmat$; the shaping adds only the second-order
term~\eqref{eq:csi_ms}, so it never dominates the baseline's own error, and capping
$\|\widehat{\bm\Xi}\|_F$ turns the penalty into a controllable knob for a robust
rate-invariant design. At $\tau{=}0$ the exact property of Lemma~\ref{lem:sep} is
recovered, and Sec.~\ref{sec:num} confirms the penalty stays small across the tested
range.
\begin{figure*}[t]\centering
\begin{tikzpicture}
\begin{groupplot}[group style={group size=3 by 1,horizontal sep=1.25cm},
  width=0.32\textwidth,height=4.35cm,xmode=log,log basis x=10,xtick={16,32,64,128,256},xticklabels={16,32,64,128,256},xminorticks=false,
  xmin=14,xmax=290,tick label style={font=\footnotesize},
  label style={font=\footnotesize},title style={font=\footnotesize}]
\nextgroupplot[xlabel={BS antennas},ylabel={Avg.\ sum rate (bits/s/Hz)},
  title={(a) Sum rate},
  legend to name=h2hleg,legend columns=4,legend cell align=left,
  legend style={at={(0.1,-15.5)},draw=none,font=\scriptsize,/tikz/every even column/.append style={column sep=3pt}}]
\addplot[black,mark=none,mark size=1.5, solid, thick] coordinates{(16,25.5261)(32,45.075)(64,62.617)(128,79.3079)(256,95.702)};\addlegendentry{Conv. ZF}
\addplot[colRZF,mark=square*,mark size=1.3,line width=\lw] coordinates{(16,26.9519)(32,45.3304)(64,62.2431)(128,76.3043)(256,84.6799)};\addlegendentry{Conv. WMMSE}
\addplot[colFLAT,mark=triangle*,mark size=1.3,dashed,line width=1.5] coordinates{(16,24.6912)(32,41.7584)(64,56.3439)(128,68.5523)(256,79.9311)};\addlegendentry{Flat WMMSE}
\addplot[colGIM,only marks,mark=diamond*,mark size=2.4,line width=1.5] coordinates{(16,26.9519)(32,45.3304)(64,62.2431)(128,76.3043)(256,84.6799)};\addlegendentry{GIM (proposed)}
\nextgroupplot[xlabel={BS antennas},ylabel={Req.\ $P_{\rm sat}$ (dBW)},
  title={(b) PA right-sizing}]
\addplot[colRZF,mark=square*,mark size=1.3,line width=\lw] coordinates{(16,7.1735)(32,7.5612)(64,8.1183)(128,9.1476)(256,11.5477)};
\addplot[colFLAT,mark=triangle*,mark size=1.3,dashed,line width=1.5] coordinates{(16,4.9897)(32,4.9897)(64,4.9897)(128,4.9897)(256,4.9897)};
\addplot[colGIM,mark=diamond*,mark size=1.6,line width=1.5] coordinates{(16,5.2504)(32,5.2227)(64,5.3399)(128,5.7117)(256,6.1721)};
\nextgroupplot[xlabel={BS antennas},ylabel={Energy eff.\ (bits/s/Hz/W)},
  title={(c) Energy efficiency}]
\addplot[colZF,mark=triangle,mark size=1.0,densely dotted] coordinates{(16,0.2501)(32,0.2213)(64,0.1516)(128,0.0944)(256,0.0563)};
\addplot[colRZF,mark=square*,mark size=1.3,line width=\lw] coordinates{(16,0.2691)(32,0.2231)(64,0.15)(128,0.0883)(256,0.0445)};
\addplot[colFLAT,mark=triangle*,mark size=1.3,dashed,line width=1.5] coordinates{(16,0.2645)(32,0.2236)(64,0.1509)(128,0.0918)(256,0.0535)};
\addplot[colGIM,mark=diamond*,mark size=1.6,line width=1.5] coordinates{(16,0.2844)(32,0.2399)(64,0.1644)(128,0.0998)(256,0.0556)};
\end{groupplot}
\node[anchor=north] at ($(group c2r1.south west)!0.5!(group c2r1.south east)+(0,-0.6cm)$)
  {\pgfplotslegendfromname{h2hleg}};
\end{tikzpicture}
\vspace{-0.3cm}
\caption{Energy-efficiency head-to-head (MU-MISO, $8$ users; Doherty PA model
of~\cite{sohrabi2025flat}). (a) GIM's sum rate equals conventional WMMSE exactly
(diamonds on the WMMSE curve; relative SINR deviation ${<}3\times10^{-11}$), while
our flat-WMMSE reimplementation pays $6$--$10\%$. (b) GIM's required PA saturation power
falls toward the complete-flat floor, up to $5.4$\,dB below conventional WMMSE at
$256$ antennas. The flat-WMMSE floor is array-size invariant
(Remark~\ref{rem:flatfloor}). \\
(c) GIM is the most energy efficient at every array
size.}
\label{fig:head2head}\end{figure*}
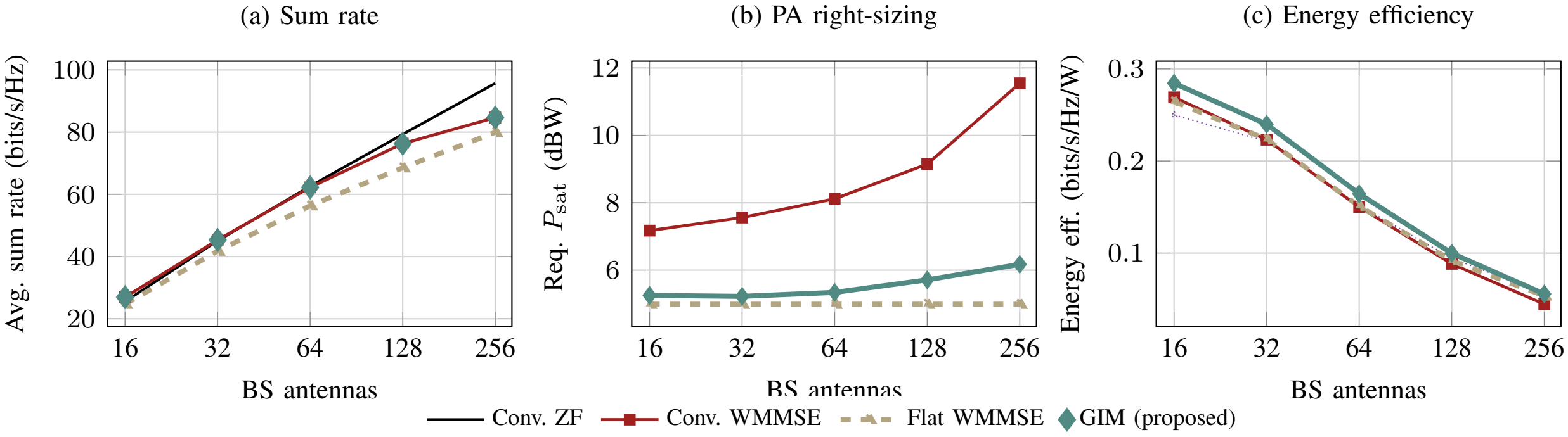
\begin{table}[t]
\centering
\caption{Headline Results of the Numerical Study}
\label{tab:results}
\footnotesize
\renewcommand{\arraystretch}{1.12}
\setlength{\tabcolsep}{3.5pt}
\begin{tabular}{@{}p{3.5cm}ll@{}}
\toprule
\textbf{Finding} & \textbf{Result} & \textbf{Regime} \\
\midrule
\multicolumn{3}{@{}l}{\textbf{\textit{Zero rate cost --- the invariance}}}\\
Rate penalty of shaping & $0$ (dev.\ $<\!\Nrel$) & all ch., all $M$\\
\addlinespace[2pt]
\multicolumn{3}{@{}l}{\textbf{\textit{Peak power and PAPC feasibility}}}\\
Peak-power gain over RZF & $1.9$--$3.4$\,dB & $K{=}4$, $M\!\le\!64$\\
Gap to SOCP optimum & $\approx\!0.3$\,dB & $K{=}4$, mean\\
RZF infeasibility removed & $22\%\!\to\!0$ & equal budgets\\
Budget-aware extra gain & $+1.1$\,dB & $50\%$ imbalance\\
\addlinespace[2pt]
\multicolumn{3}{@{}l}{\textbf{\textit{Energy efficiency vs.\ flat precoding}}}\\
Flat-precoder penalty (ours) & $5$--$10\%$ & $K{=}8$\\
EE gain over WMMSE & up to ${\sim}12\%$ & right-sized\\
$P_{\rm sat}$ cut vs.\ WMMSE & up to $\NpsatBig$\,dB & $256$ antennas\\
\addlinespace[2pt]
\multicolumn{3}{@{}l}{\textbf{\textit{Large-array scaling}}}\\
Headroom fit & $\NlogA{+}\NlogB\ln M$ & $K{=}8$, $R^2{=}\NlogR$\\
Benefit, near-full load & $0.86$\,dB\,(${>}0$) & $M/K{=}1.3$\\
\addlinespace[2pt]
\multicolumn{3}{@{}l}{\textbf{\textit{Robustness}}}\\
Imperfect-CSI extra penalty & $\leq\!\NcsiPen\%$ & $\tau^2{=}0.1$\\
\bottomrule
\end{tabular}
\end{table}
\section{Numerical Results}
\label{sec:num}
\subsection{Setup}
Unless noted, $\sigma^2{=}1$, equal SINR targets, i.i.d.\ Rayleigh fading, and the
Doherty PA model of Sec.~\ref{sec:ee}. The per-antenna budget is $0.5$\,W, so the
total power scales with $M$ (a genuine per-antenna constraint). We compare
conventional ZF, conventional WMMSE \cite{shi2011wmmse,christensen2008} (the sum-rate reference),
\emph{flat WMMSE} (our own equal-power projection of the WMMSE precoder, in the
spirit of the complete-flat design of~\cite{sohrabi2025flat} but not a reproduction
of its optimisation; the reported $5$--$10\%$ is relative to this projection
baseline), and the proposed GIM (Algorithm~\ref{alg:gim} on
the WMMSE precoder), all rescaled by the common $c$ of~\eqref{eq:common_scale} to
meet identical SINR targets. The peak-power and feasibility study
(Figs.~\ref{fig:peak}--\ref{fig:gainM}) uses $1500$ realisations per point; the
large-array energy-efficiency and scaling experiments use $10$--$160$, more at
smaller arrays, with the paired SOCP~\cite{boyd2004convex,cvx,gb08,garstka2021cosmo}
solved per trial as the within-family optimum.
Table~\ref{tab:results} collects the main
numbers within the subsections.
\subsection{Peak power and PAPC feasibility}
The peak instance (P1) is feasibility-critical. Fig.~\ref{fig:peak} plots the peak
per-antenna power versus the SINR target at $M{=}16$: GIM runs parallel to the RZF
baseline at a constant reduction near $2.7$\,dB, SINR-independent because the common
scale~\eqref{eq:common_scale} cancels in the ratio, and coincident with the paired
SOCP optimum. Fig.~\ref{fig:feas} reports PAPC infeasibility versus budget
imbalance. At equal budgets the RZF baseline already violates on about
$\NfeasZero\%$ of channels; GIM removes essentially all violations across the
moderate-imbalance regime, while the non-peak-aware WMMSE violates far
more---confirming Theorem~\ref{thm:manifold} in probability.
Fig.~\ref{fig:gainM} shows the peak-power gain across four user loads. For
$K{=}4$ it grows from about $1.9$\,dB at $M{=}8$ to about $3.4$\,dB at $M{=}64$ with
diminishing returns, the finite-array face of the law of
Prop.~\ref{prop:scaling}, and the single-loop solver stays within about $0.3$\,dB of
the paired SOCP optimum (Fig.~\ref{fig:peak}; closer at smaller arrays). The gain falls with load---to
$2.9$, $2.3$, $1.4$\,dB at $K{=}8,16,64$---as the null space contracts and the
baseline flattens.
\begin{figure*}[t]\centering
\begin{tikzpicture}
\begin{groupplot}[group style={group size=2 by 1,horizontal sep=1.6cm},
  width=0.40\textwidth,height=4.15cm,xmode=log,log basis x=10,xminorticks=false,
  tick label style={font=\footnotesize},label style={font=\footnotesize},
  title style={font=\footnotesize}]
\nextgroupplot[xtick={16,64,256,1024,4096},xticklabels={16,64,256,1024,4096},
  xlabel={BS antennas $M$ ($K{=}8$)},ylabel={Peak reduction (dB)},
  title={(a) Large-array scaling: headroom $\sim\log M$},
  legend pos=north west,legend cell align=left,
  legend style={font=\tiny,draw=none,fill opacity=0.9},xmin=14,xmax=4600]
\addplot[colSOCP,line width=1.0pt,no marks] coordinates{(16,2.472)(4096,4.586)};
\addplot[colRZF,only marks,mark=square*,mark size=1.3] coordinates{(16,2.27)(32,2.75)(64,3.06)(128,3.39)(256,3.59)(512,3.92)(1024,4.06)(2048,4.23)(4096,4.49)};
\addplot[colGIM,mark=diamond*,mark size=1.6,dashed,line width=1.5] coordinates{(16,2.01)(32,2.56)(64,2.83)(128,3.03)(256,3.0)(512,3.01)(1024,2.82)(2048,2.64)(4096,2.6)};
\legend{$\Theta(\log M)$ fit,headroom,GIM (realised)}
\nextgroupplot[xtick={8,16,32,64,128,256,384},xticklabels={8,16,32,64,128,256,384},
  xlabel={Users $K$ ($M{=}512$)},ylabel={Peak reduction (dB)},
  title={(b) User loading: benefit tracks $M-K$},xmin=7,xmax=430]
\addplot[colGIM,mark=diamond*,mark size=1.6,line width=1.5] coordinates{(8,2.98)(16,2.24)(32,1.8)(64,1.37)(128,0.9827395092176325)(256,0.8900367143355973)(384,0.8635670932105228)};
\end{groupplot}\end{tikzpicture}
\caption{Scaling, zero rate cost throughout (relative SINR ${<}3\times10^{-11}$).
(a) Fixed $K{=}8$: the available headroom (baseline peak-to-average) grows as
$\Theta(\log M)$---fit $1.42{+}0.38\ln M$, $R^2{=}0.98$---and GIM realises it to
${\sim}512$ antennas (beyond which a fixed iteration budget under-flattens, an
algorithmic not a degrees-of-freedom limit). Energy-efficiency gain peaks near
$11.6\%$. (b) Fixed $512$ antennas: the benefit tracks the null-space dimension
$M{-}K$, from $2.98$\,dB at $M/K{=}64$ to $0.86$\,dB at near-full load
$M/K{=}1.3$, positive even at the extreme.}
\label{fig:scaling}\end{figure*}
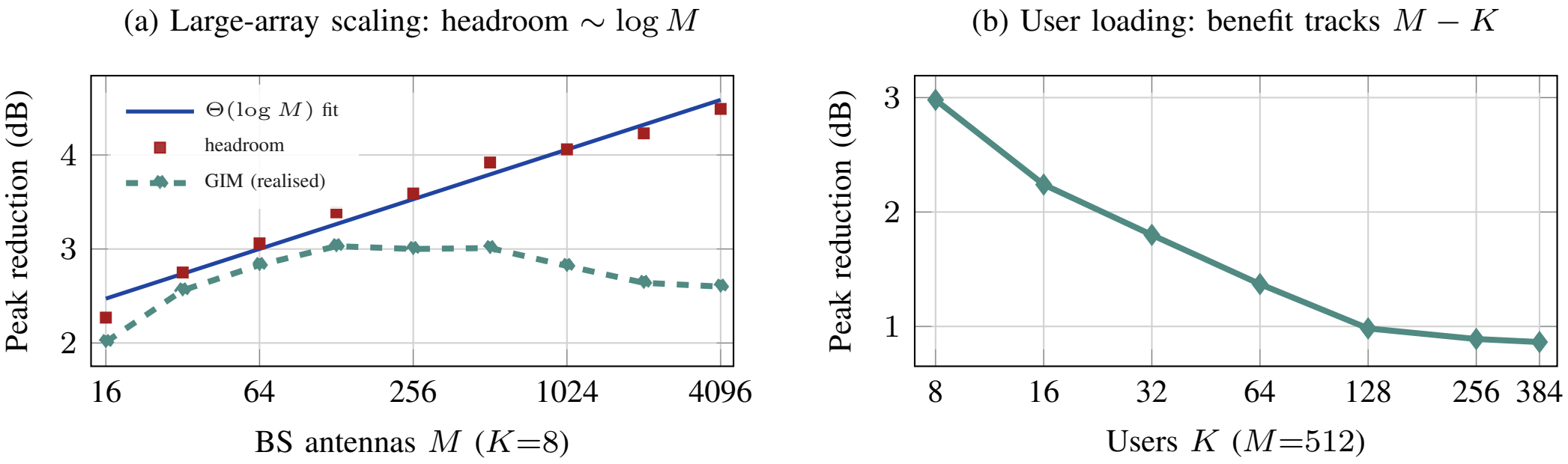
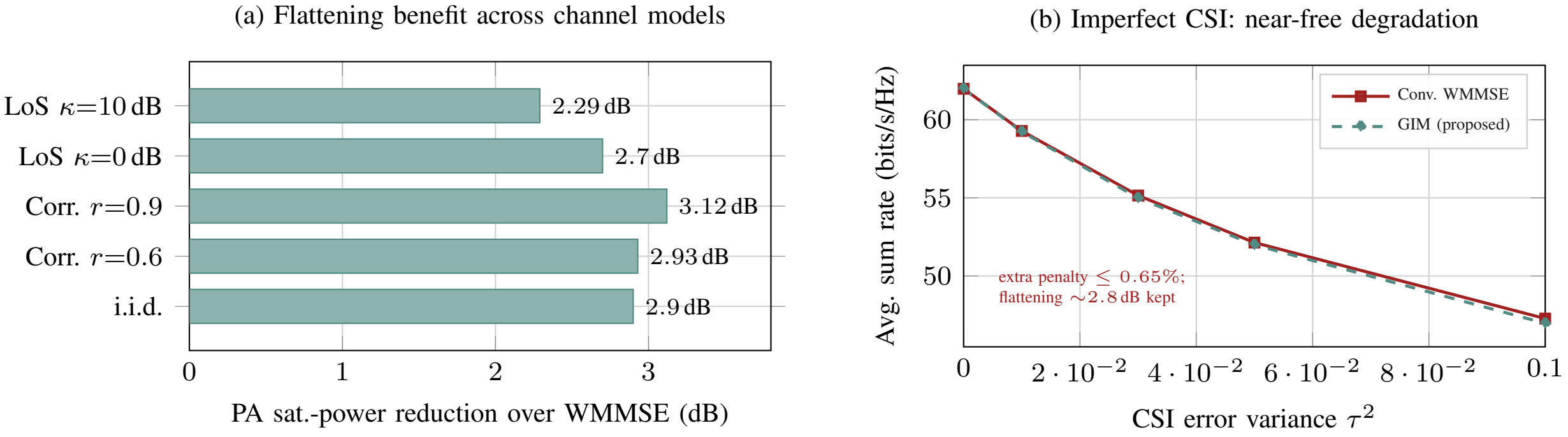
\begin{figure*}[t]\centering
\begin{tikzpicture}
\begin{groupplot}[group style={group size=2 by 1,horizontal sep=2.0cm},
  width=0.42\textwidth,height=4.5cm,tick label style={font=\footnotesize},
  label style={font=\footnotesize},title style={font=\footnotesize}]
\nextgroupplot[xbar,y=0.52cm,enlarge y limits=0.22,xmin=0,xmax=3.8,
  ytick={0,1,2,3,4},yticklabels={{i.i.d.},{Corr.\ $r{=}0.6$},{Corr.\ $r{=}0.9$},{LoS $\kappa{=}0$\,dB},{LoS $\kappa{=}10$\,dB}},
  nodes near coords={\scriptsize\pgfmathprintnumber[fixed,precision=2]{\pgfplotspointmeta}\,dB},
  nodes near coords style={font=\tiny},
  xlabel={PA sat.-power reduction over WMMSE (dB)},
  title={(a) Flattening benefit across channel models}]
\addplot[fill=colGIM!65,draw=colGIM] coordinates{(2.9,0)(2.93,1)(3.12,2)(2.7,3)(2.29,4)};
\nextgroupplot[xlabel={CSI error variance $\tau^2$},
  ylabel={Avg.\ sum rate (bits/s/Hz)},xmin=0,xmax=0.1,
  title={(b) Imperfect CSI: near-free degradation},
  legend pos=north east,legend cell align=left,
  legend style={font=\tiny,draw=gray!40,fill opacity=0.9}]
\addplot[colRZF,mark=square*,mark size=1.3,line width=\lw] coordinates{(0.0,61.98)(0.01,59.283)(0.03,55.15)(0.05,52.139)(0.1,47.276)};
\addplot[colGIM,mark=diamond*,mark size=1.6,dashed,line width=\lw] coordinates{(0.0,61.98)(0.01,59.224)(0.03,54.99)(0.05,51.991)(0.1,46.969)};
\node[font=\tiny,colRZF,align=left,anchor=south west] at (axis cs:0.004,47.3)
  {extra penalty $\leq0.65\%$;\\ flattening ${\sim}2.8$\,dB kept};
\legend{Conv. WMMSE,GIM (proposed)}
\end{groupplot}\end{tikzpicture}
\caption{Robustness ($64$ antennas, $8$ users; $r$ the transmit correlation
coefficient, $\kappa$ the Rician factor). (a) The flattening benefit holds
across i.i.d., spatially correlated, and LoS channels ($2.3$--$3.1$\,dB), with the
sum rate unchanged in every case (relative SINR ${\sim}10^{-13}$)---the
zero-rate-cost property is algebraic (Sec.~\ref{sec:robust}). (b) Under imperfect
CSI the conventional and GIM rates fall together; GIM's additional penalty stays
below $0.65\%$ to estimation-error variance $0.1$.}
\label{fig:robust}\end{figure*}
\subsection{Per-antenna versus common budgets}
Real arrays have heterogeneous per-antenna limits from process spread and thermal
conditions. Fig.~\ref{fig:perm} compares the budget-blind common-$P$ design
($\min\max_m f_m$) with the budget-aware design ($\min\max_m f_m/P_m$) of
Sec.~\ref{sec:precoder}. They approximate at equal budgets; as imbalance grows the
budget-aware design pulls ahead---steering power toward the generous ports rather
than merely flattening---by about $0.4$\,dB at $30\%$ and $1.1$\,dB at $50\%$, while
the common-$P$ gain stays flat. The advantage widens with the array, as the richer
null space gives more room to redistribute, quantifying the value of the truly
per-antenna constraint and complementing Fig.~\ref{fig:feas}.
\subsection{Energy-efficiency head-to-head}
Fig.~\ref{fig:head2head} reports the comparison at $K{=}8$ over the antenna
count. In panel (a) the GIM sum rate coincides with conventional WMMSE (markers on
the WMMSE curve), the empirical signature of the iso-rate manifold of
Fig.~\ref{fig:concept}; our equal-power projection of WMMSE (flat WMMSE; in the
spirit of~\cite{sohrabi2025flat}, not a reproduction) pays the $5$--$10\%$ penalty of
Table~\ref{tab:results}. In panel (b) the GIM required PA saturation power falls to
within a fraction of a dB of the complete-flat floor and well below conventional
WMMSE at large arrays, whose floor is array-size invariant (Remark~\ref{rem:flatfloor}).
In panel (c) GIM is more energy efficient than both conventional and flat WMMSE at
every array size (conventional ZF, with its higher raw rate, overtakes only at the
largest array); the margin over conventional WMMSE widens with the array---about
$13\%$ at $128$ antennas, near $12\%$ in the controlled scaling run of
Fig.~\ref{fig:scaling}---while flat WMMSE is less efficient than conventional at the
smallest array, where its rate penalty outweighs the amplifier saving. The GIM
advantage holds throughout because its rate cost is zero. The per-antenna
distribution at $128$ antennas tells the same story: conventional WMMSE has a long
back-off tail, flat WMMSE is a point mass at the budget, and GIM is a tight near-flat
spread at zero rate cost.
\subsection{Scaling and user loading}
Fig.~\ref{fig:scaling}(a) confirms the logarithmic law of Prop.~\ref{prop:scaling}: the predicted headroom
tracks the fit of Table~\ref{tab:results} out to $4096$ antennas, and the single-loop
solver realises essentially all of it up to about $512$ antennas under a \emph{fixed}
iteration budget. The small shortfall at the largest arrays is that capped budget
alone (the null-space dimension grows linearly in $M$, so more iterations close it),
a solver setting, not a limit of the method. Fig.~\ref{fig:scaling}(b) is a loading
stress test at $512$ antennas: the benefit decreases smoothly from $2.98$\,dB at
$M/K{=}64$ to $0.86$\,dB at near-full load $M/K{=}1.3$, as a heavier load both shrinks
the null space and, by the law of large numbers, flattens the baseline, leaving less
to redistribute; it stays strictly positive even when users nearly saturate the
array. Across every point the rate is preserved: the relative SINR deviation stays
below $\Nrel$.
\subsection{Robustness to channel model and CSI}
Fig.~\ref{fig:robust}(a) shows the flattening benefit across channel models:
$2.3$--$3.1$\,dB for i.i.d., spatially correlated, and LoS channels, with the sum
rate unchanged throughout, as Sec.~\ref{sec:robust} predicts---larger under
correlation (a peakier baseline), smaller under strong LoS (more even loading).
Under imperfect CSI (Fig.~\ref{fig:robust}(b)) the conventional and GIM rates fall
together; the additional GIM penalty stays below the Table~\ref{tab:results} bound
up to error variance $0.1$, and the $2.8$\,dB flattening is retained.
\section{Conclusion}
\label{sec:conclusion}
We showed that for the RZF/MMSE baseline the precoders sharing its effective
channel form a rate-invariant manifold on which any convex nondecreasing functional
of the per-antenna power profile---the peak power or an amplifier-efficiency
surrogate, with flatness pursued through the peak---is minimised at exactly zero
rate cost. When the array equalises, the flat optimum is the minimax (Chebyshev,
equiripple) optimum of the per-antenna loads, equivalently their max--min-fair
allocation across amplifiers: a minimax-fairness reading of energy-efficient
precoding that the rate-invariant manifold delivers for free. The GIM precoder attains the
per-antenna flatness and amplifier right-sizing of state-of-the-art flat precoding
while preserving the full sum rate exactly, and, under right-sized PAs, is more energy
efficient than both conventional and flat WMMSE across the tested arrays. The attainable peak-to-average excess grows only as $\Theta(\log M/K)$,
so the dB gain persists but grows very slowly, and is realisable at all array sizes
because the null-space dimension grows linearly. The zero-rate-cost property is
algebraic and survives correlation, LoS, and (approximately) imperfect CSI. Fully
robust rate-invariant shaping and the cell-free extension are promising directions.
\section{Acknoledgments}
\label{sec:ack}
Author thanks the initial discussions and insights from Prof. Dr. Leo van Biesen with whom this work and journey started more than 20 years ago. Claude (Opus 4.8) was used to assist this research including one part of the software used for the numerical computations, unifying editing, converting hand-drawn ideas to figures, and numerical exploration of conjectures during the research process. Gemini was used to search literature. The model choices, derivations, results and their interpretation are the author's own.
\appendices
\section{Proof of Lemma~\ref{lem:sep}}
\label{app:sep}
Since $\Hmat\bOmega{=}\bm0$, we have
$\Hmat\Wmat(\bPhi){=}\Hmat\Wmat_0{+}\Hmat\bOmega\bPhi{=}\Hmat\Wmat_0$ for all
$\bPhi$. The effective channel $\Hmat\Wmat$ is therefore independent of $\bPhi$.
Each SINR in~\eqref{eq:sinr} is a function of $\Wmat$ only through the entries of
$\Hmat\Wmat$, so every SINR is independent of $\bPhi$.
\section{Proof of Theorem~\ref{thm:manifold}}
\label{app:manifold}
\emph{(i) Convexity, attainment, and zero rate cost.} Each
$f_m(\bPhi){=}\|\bm{e}_m^T(\Wmat_0{+}\bOmega\bPhi)\|^2$ is the squared norm of an
affine map of $\bPhi$, hence a convex quadratic. A convex nondecreasing $\Jfun$ of
convex components is convex~\cite[\S3.2]{boyd2004convex}. The objective depends on
$\bPhi$ only through the physical correction
$\bm{\Xi}{=}\bOmega\bPhi{\in}\mathrm{Range}(\bOmega)$. The bound
$\max_m\|\bm e_m^T(\Wmat_0{+}\bm\Xi)\|^2{\ge}M^{-1}(\|\bm\Xi\|_F{-}\|\Wmat_0\|_F)^2$
shows the objective is coercive in $\bm\Xi$, so a minimiser exists. Zero rate cost
is Lemma~\ref{lem:sep}.

\noindent
\emph{(ii) Active-set balance and equalisation.} By Danskin's theorem the
subdifferential of the pointwise maximum is the convex hull of the active
gradients $\nabla_{\bPhi}f_m{=}\bOmega^H\bm e_m\bm e_m^T(\Wmat_0{+}\bm\Xi)$.
Stationarity gives the stated balance. Full equalisation requires solving
$f_m(\bPhi){=}\tau$ for all $m$: $2(M{-}K)K$ real unknowns against $M$ equations, so
feasibility grows with $M{-}K$ (a necessary, not sufficient, count for a quadratic
system); the binding constraint is the floor $\tau^\star{\ge}\bar f_0$ of
App.\ref{app:ee}. We state equalisation as conditional on solvability, confirmed in
Sec.~\ref{sec:num}.

\noindent
\emph{(iii) Strict improvement.} For a continuous channel law the baseline peak is
attained at a \emph{unique} antenna $m^\star$ a.s.\ (a tie $f_i(\bm0){=}f_j(\bm0)$
confines $\Hmat$ to a measure-zero set), so $m^\star$ has a strictly lower runner-up.
The Wirtinger derivative of the only $\bPhi^H$-linear term of $f_{m^\star}$ at
$\bPhi{=}\bm0$ is $\bOmega^H\bm e_{m^\star}\bm e_{m^\star}^T\Wmat_0$, non-zero under
the stated conditions. A step along its negative strictly decreases $f_{m^\star}$,
and no other antenna overtakes for a small enough step, so the peak decreases. (At a
\emph{tied} active set the baseline can already be optimal---e.g.\ $M{=}2$, $K{=}1$,
$\Hmat{=}[1,1]$, balanced gradients---where strict descent needs
$\bm0{\notin}\mathrm{conv}\{\nabla_{\bPhi}f_m{:}m{\in}\mathcal A\}$; this is the
measure-zero exception excluded above.)
\section{Proof of Proposition~\ref{prop:ee}}
\label{app:ee}
A port radiating $f_m$ under right-sized hardware needs
$P_{{\rm sat},m}{=}10\log_{10}f_m{+}c$ (fixed knee and insertion-loss $c$), and the
baseline peak port sets $P_{\rm sat}{=}10\log_{10}f_{\max}{+}c$. Since $\Wmat_0$'s
columns lie in $\mathrm{Range}(\Hmat^H)$ and $\bm\Xi{=}\bOmega\bPhi$ in $\ker(\Hmat)$,
$\sum_m f_m{=}\|\Wmat_0\|_F^2{+}\|\bm\Xi\|_F^2{\ge}\|\Wmat_0\|_F^2$, so the minimax
level obeys $\tau^\star{=}\min_{\bPhi}\max_m f_m{\ge}\bar f_0$. Peak minimisation at
zero rate cost (Lemma~\ref{lem:sep}) thus cuts the required saturation power to
$10\log_{10}\tau^\star{+}c$, a reduction of
$10\log_{10}(f_{\max}/\tau^\star){\le}10\log_{10}\rho$ dB, with equality only when the
baseline is already flat ($f_{\max}{=}\bar f_0$). The rate is unchanged, so efficiency
rises by the consumed-power drop. Complete-flat precoding instead fixes the total
power, reaching $\bar f_0{\le}\tau^\star$ but at rate $R_{\rm flat}{\le}R_0$; with
consumed $P_0$, $P_{\rm flat}{\le}P_0$, ${\rm EE}/{\rm EE}_{\rm
flat}{=}(R_0/R_{\rm flat})(P_{\rm flat}/P_0){>}1$ whenever the recovered-rate factor
dominates (Sec.~\ref{sec:num}).
\section{Proof of Proposition~\ref{prop:scaling}}
\label{app:scaling}
We argue in the favourable-propagation regime, where the regularised Gram is well
conditioned and the per-antenna load concentrates, up to a common scale, to the
matched-filter form $f_m{=}\sum_{k}p_k|H_{km}|^2$; the RZF curve is confirmed
numerically in Fig.~\ref{fig:scaling}. This is a sum of $K$ exponential terms (a
Gamma variate for equal targets), with mean $\bar f_0{=}\Theta(K)$ and an exponential
right tail with scale $\Theta(\bar f_0/K)$. By the standard extreme-value estimate
for the maximum of $M$ nearly independent variables with an exponential tail,
$\mathbb E[f_{\max}]$ exceeds the mean by of order $\log M$ times the tail scale,
giving $\mathbb E[f_{\max}]{=}\bar f_0(1{+}\Theta(\tfrac{\log M}{K}))$ and
$\rho{=}1{+}\Theta(\tfrac{\log M}{K})$. The excess $\rho{-}1$ is thus logarithmic
in $M$, and the dB reduction $10\log_{10}\rho$ grows more slowly still. The null
space has dimension $M{-}K$, linear in $M$, so the degrees of freedom for
equalisation remain abundant (of order $M$). For fixed $M$ and $K$ growing toward
$M$, $f_m/K$ converges to its mean with variance $O(1/K)$ by the law of large
numbers, so $\rho{\to}1$ while $M{-}K$ shrinks.
\section{Proof of Proposition~\ref{prop:corr}}
\label{app:corr}
Since $\Hmat\bOmega{=}\bm0$ for any full-rank $\Hmat$, Lemma~\ref{lem:sep} gives
exact invariance under correlated and Rician channels alike, so the rate cost is
zero. The attainable reduction is governed by $\rho$. \emph{(i)} With
$\Hmat{=}\bm G\bm R^{1/2}$ the per-antenna load is shaped by $\bm R$. Concentrating
$\bm R$ on fewer dominant eigendirections typically makes the baseline per-antenna
powers more unequal and raises $\rho$, with the i.i.d.\ case $\bm R{=}\bm I$ usually
the least peaky. The effect is set by the diagonal of the effective per-antenna
covariance, so an eigenvector orientation aligned with the array can run counter to
the trend. \emph{(ii)} As $\kappa{\to}\infty$ the channel tends to its unit-modulus
LoS steering component, so the baseline per-antenna powers tend to a common value and
$\rho{\to}1$ (exactly for a structured array, approximately for generic angles; close
user angles can instead cause ill-conditioning). These are tendencies for the
simulated model, confirmed numerically in Sec.~\ref{sec:num}, not universal
monotonicity.
\section{Proof of Proposition~\ref{prop:csi}}
\label{app:csi}
On the true channel $\Hmat\Wmat(\bPhi){=}\Hmat\Wmat_0{+}\Hmat\widehat\bOmega\bPhi$;
since $\widehat\Hmat\widehat\bOmega{=}\bm0$ and $\Hmat{=}\widehat\Hmat{+}\bm E$, this
is $\Hmat\Wmat_0{+}\bm E\widehat{\bm\Xi}$ with $\widehat{\bm\Xi}{=}\widehat\bOmega\bPhi$,
i.e.~\eqref{eq:csi_leak}. For each interferer $i{\ne}k$, $|[\Hmat\Wmat_0]_{ki}|^2$
changes by $2\Re\{[\Hmat\Wmat_0]_{ki}^*[\bm E\widehat{\bm\Xi}]_{ki}\}{+}|[\bm
E\widehat{\bm\Xi}]_{ki}|^2$. The first term is affine in $\bm E$ and nonzero (RZF
retains interference) but has zero conditional mean, as $\Wmat_0$'s columns lie in
$\mathrm{Range}(\widehat\Hmat^H)$ while $\widehat{\bm\Xi}{\in}\ker(\widehat\Hmat)$,
orthogonal in expectation to the zero-mean $\bm E$. Summed over users, the
off-diagonal entries are bounded by the leakage energy $\mathbb E\|\bm
E\widehat{\bm\Xi}\|_F^2{=}\mathrm{tr}(\widehat{\bm\Xi}^H\,\mathbb E[\bm E^H\bm
E]\,\widehat{\bm\Xi})$; with i.i.d.\ $\CN(0,\tau^2)$ entries,
$\mathbb E[\bm E^H\bm E]{=}K\tau^2\bm I_M$ ($\bm E\in\CC^{K\times M}$), so
$\mathbb E\|\bm E\widehat{\bm\Xi}\|_F^2{=}K\tau^2\|\widehat{\bm\Xi}\|_F^2$,
which is~\eqref{eq:csi_ms}, of second order in $\tau$. At $\tau{=}0$ it vanishes and
the exact zero-cost property of Lemma~\ref{lem:sep} is recovered.
\section{Proof of Propositions~\ref{prop:mrt} and~\ref{prop:zf}}
\label{app:asym}
Limits are taken on the unit-power-normalised, SINR-scaled baseline \emph{direction}
$\Wmat_0$ of Sec.~\ref{sec:precoder}, so the baseline tends to a non-zero limit, not
$\bm0$.
\emph{Low-SNR and large-array limit.} As $\sigma^2{\to}\infty$,
$\zmat{=}\bm I_M{+}\tfrac1{\sigma^2}\Hmat^H\bLambda\Hmat{\to}\bm I_M$, so the
normalised $\Wmat_{\rm RZF}$ tends to the normalised $\Hmat^H\bP^{1/2}$, the MRT
baseline; being convex and coercive in $\bm\Xi$ (Theorem~\ref{thm:manifold}(i)), the
objective has a unique minimiser that, by continuity in $\Wmat_0$, converges to the
GIM-shaped MRT precoder. In the joint limit with fixed $M/K$, the load
$\sum_k p_k|H_{km}|^2$ concentrates (variance $O(1/K)$), so its peak-to-average ratio
tends to one and the correction vanishes (plain MRT); for fixed $K$ the maximum over
$M$ ports grows as $\Theta(\log M)$ (Prop.~\ref{prop:scaling}), so the ratio diverges
and the correction persists.

\emph{High-SNR limit.} As $\sigma^2{\to}0$ the normalised baseline tends to the
zero-forcing direction $\Hmat^\dagger\tilde\bP^{1/2}$ ($\tilde\bP$ diagonal); every
manifold member is zero-forcing since $\Hmat\Wmat(\bPhi){=}\Hmat\Wmat_0$ tends to the
same diagonal (Lemma~\ref{lem:sep}), and the correction reshapes the per-antenna
power within this zero-interference class. Baseline and correction lie in
$\mathrm{Range}(\Hmat^H)$ and $\ker(\Hmat)$, of the same order in $\sigma^2$; as the
zero-forcing baseline satisfies Theorem~\ref{thm:manifold}(iii), the correction
persists and the limit is the minimum-peak-power zero-forcing precoder within the
manifold, not the pseudo-inverse.
\bibliographystyle{ieeetr}
\bibliography{GIM_references}
\end{document}